\documentclass[10pt,a4paper]{article}
\usepackage[margin=24mm,top=24mm,bottom=25mm]{geometry}
\usepackage[T1]{fontenc}
\usepackage{lmodern}
\usepackage{amsmath,amssymb,amsthm,booktabs,graphicx,xcolor}
\usepackage{microtype}
\usepackage{placeins}
\usepackage{caption}
\usepackage[bookmarksnumbered=true,hypertexnames=false]{hyperref}
\definecolor{ink}{rgb}{0.04,0.22,0.39}
\hypersetup{colorlinks=true,linkcolor=ink,citecolor=ink,urlcolor=ink,
  pdftitle={Empirical evidence of a scaling advantage for quantum backtracking on positive 1-in-3 SAT},pdfauthor={Jiapei Zhuang and Yaocheng Chen}}
\newtheorem{theorem}{Theorem}
\newtheorem{proposition}{Proposition}
\newtheorem{lemma}{Lemma}
\newtheorem{corollary}{Corollary}
\newcommand{\Qz}{P_{0}}
\newcommand{\Qd}{P_{3/2}}
\newcommand{\gap}{G_{q,p}}
\newcommand{\ieq}{\mathbf{1}}
\renewcommand{\arraystretch}{1.13}
\begin{document}
\begin{center}
{\LARGE\bfseries Empirical evidence of a scaling advantage\\[3pt]
for quantum backtracking on positive 1-in-3 SAT\par}
\vspace{12pt}
{\large Jiapei Zhuang$^1$\qquad Yaocheng Chen$^{2,*}$\par}
\vspace{5pt}
{\small $^1$Quantum Science Center of Guangdong-Hong Kong-Macao Greater Bay Area,\\
Shenzhen 518045, China\par}
{\small $^2$Instituto de Astronomia, Geof\'isica e Ci\^encias Atmosf\'ericas, Universidade de S\~ao Paulo,\\
S\~ao Paulo 05508-090, Brazil\par}
{\small \href{mailto:jpzhuangphy@gmail.com}{\texttt{jpzhuangphy@gmail.com}}\qquad
$^*$Corresponding author\enspace \href{mailto:yaochengchen@usp.br}{\texttt{yaochengchen@usp.br}}\par}
\end{center}
\begin{abstract}
\noindent We find empirical evidence of a scaling advantage under an idealized quantum backtracking cost model for positive 1-in-3 SAT. Across 2600 SAT-conditioned formulas (1600 to 3200 variables), we compare $\sqrt{F}$ ($F$ nodes through the first solution) with five CDCL conflict baselines. At the 90th percentile, the fitted base is 1.002324 for $\sqrt{F}$ versus at least 1.003016 for CDCL, and simultaneous bounds favor $\sqrt{F}$ across the 75th to 95th percentiles against four fully observed baselines. Including a depth factor of $d^{3/2}$ makes the 90th-percentile comparison inconclusive, and these fits establish neither an asymptotic separation nor a runtime speedup. To clarify what tree statistics certify about the quantum walk, we analyze phase precision in Montanaro's detector. On finite rooted trees with unmarked root and marks confined to leaves, the root law of $X=1/\sin^2(\theta/2)$ given eigenphase $\theta\ne0$ coincides with that of an unmarked weighted tree, yielding subtree sums for its mean $\mu$ and variance $V$. For $\mu\ge4$, the mean approximation to the zero-outcome probability has error at most $\rho V/\mu^2$ (nonzero-phase mass $\rho$), uniformly in averaging length, with optimal constant one. Yet no fixed number of moments of $X$ determines the minimum precision across unmarked full binary trees: under a 24-of-64 rule, for any false-positive target in $(0,1)$, equal-size, equal-depth pairs match arbitrarily many moments yet differ by one phase bit on an unbounded dyadic grid at a common root weight depending on order and target. Size and root weight predict the minimum tested precision on all 149 held-out nonterminal unsatisfiable components (145 certified directly, four via retrospective refinements); without lookahead, direct propagation yields three one-bit underestimates among 678 additional unsatisfiable components.
\end{abstract}

\section{Introduction}\label{sec:intro}

How much can a classical search tree tell us about the cost of quantum backtracking? On a satisfiable instance, a classical solver stops at the first solution, and the length of this traversal prefix defines an idealized benchmark for quantum search; by contrast, the phase-estimation precision required by a quantum walk on the complete tree depends on spectral information from the full branching structure. We study both questions on positive 1-in-3 SAT, comparing how prefix costs grow against classical SAT solvers across large instances while establishing sharp conditions and limits for certifying detector precision from classical tree statistics.

Turning to precision certification, a quantum backtracking detector uses a walk on a search tree to decide whether any leaf is marked. Suppose we know the number of vertices but cannot afford to simulate the walk. How many bits of phase estimation suffice to reject a tree with no marked leaf at a given error probability? Even one extra bit approximately doubles the number of controlled walk steps. In our positive 1-in-3 SAT study, a prediction based on tree size and root weight selects the right precision on all 149 nonterminal negative components in a held-out sample. Yet two unmarked trees with just 23 vertices each require different precisions even when their depths and first two inverse spectral moments agree (Figure~\ref{fig:boundary}). This discrepancy persists at any prescribed finite moment order if the two trees can share a suitably chosen root weight.

The distinction is between estimating a probability and deciding which side of a threshold it falls on. A coarse description of a tree can settle the decision if the approximation error is smaller than the distance to the threshold. Near the threshold, small differences in the placement of branches matter. We give a way to compute such an error bound and show where the information it uses runs out.

\paragraph{Detection and search.}
Montanaro's detector takes an upper bound on the size of the complete tree~\cite{mont}. The number of vertices that a classical depth-first search visits before finding its first solution can be exponentially smaller. Ambainis and Kokainis~\cite{ak} exploit this stopping rule by estimating traversal prefixes. Their algorithm incurs additional depth dependence. For trees with marked vertices, effective resistance quantifies how the location of the marks affects search~\cite{jarret}. We keep these notions of cost separate. A comparison of runtimes would also require a classical competitor~\cite{ronnow} and a cost model for quantum operations~\cite{babbush}. Campbell et al.~\cite{campbell} estimated circuit resources for constraint problems, and Brehm and Weggemans~\cite{brehm} studied how structure, output requirements and fault tolerance affect the prospects for quantum advantage in $k$-SAT.

We use positive one-in-three satisfiability (positive 1-in-3 SAT), an NP-complete problem~\cite{schaefer,kalapala} in which exactly one of three distinct, unnegated variables per clause must be true. This form of exact cover has served as a benchmark for adiabatic algorithms~\cite{farhi}. Recent quantum solvers reduce the search space via static parity relaxation~\cite{lu} or dependency-based structural reduction~\cite{dcra}. We maintain parity relations dynamically during backtracking on random formulas at density 0.626, near the estimated transition~\cite{raymond}. Variables occurring in just one clause can give a core assignment many extensions. This separates the effort to reach one witness from the number of ways to complete it.

\paragraph{Main results and roadmap.}
We provide empirical evidence of a scaling advantage for quantum backtracking under an idealized cost model and establish mathematical limits on what classical search-tree statistics can certify about quantum-walk performance. Because the walk explores a fixed classical search tree, the branching rule determines the tree that the quantum algorithm must access, as also seen in hybrid divide-and-conquer tree searches for SAT~\cite{rennela}. Our contributions span four parts:
\begin{itemize}
\item \textbf{Empirical scaling advantage under an idealized cost model (Section~\ref{sec:results}).} Across 2600 SAT-conditioned positive 1-in-3 SAT formulas ($n=1600$ to $3200$), the square-root prefix proxy $\sqrt{F}$ grows more slowly than all five CDCL conflict baselines at the 90th percentile in both a five-size exponential fit and two adjacent windows, with a simultaneous 95\% band favoring $\sqrt{F}$ across the 75th through 95th percentiles against four complete baselines.
\item \textbf{Sensitivity to depth, instance selection, and coherent access costs (Sections~\ref{sec:search}, \ref{sec:peel}, and~\ref{sec:results}).} We quantify how a single witness can certify exponentially many unvisited leaves, explain why a $d^{3/2}$ depth factor can reverse finite-size comparisons even though it preserves asymptotic exponential rates in the limit, and bound the sensitivity to unmodeled polynomial oracle overhead.
\item \textbf{Spectral formulas and sharp precision guarantees (Sections~\ref{sec:walk}--\ref{sec:tests}).} For $X=1/\sin^2(\theta/2)$ at nonzero eigenphase $\theta$, Theorem~\ref{prop:moment} represents the conditional root distribution by a walk on an unmarked weighted tree, yielding linear-time subtree sums for its mean and variance. Theorem~\ref{thm:uniform} bounds the zero-outcome error of the mean approximation uniformly in averaging length for $\mu\ge 4$ with optimal constant one, certifying all 149 held-out nonterminal negative SAT components (with four local refinements).
\item \textbf{Fundamental limits of finite-moment prediction (Section~\ref{sec:certification}).} Theorem~\ref{thm:finite} constructs equal-size, equal-depth full binary trees matching arbitrarily many moments of $X$ whose probabilities first separate at a known dyadic length, and Corollary~\ref{cor:risk} turns this into a one-bit precision separation at any fixed false-positive target on an unbounded dyadic grid for a suitably chosen common root weight.
\end{itemize}

\section{Search model and tree sizes}\label{sec:search}

\subsection{Parity constraints and propagation}

Let $x_i\in\{0,1\}$. Every exact-one clause $x_a+x_b+x_c=1$ implies the linear parity constraint $x_a\oplus x_b\oplus x_c=1$. Dropping variables absent from all clauses leaves $n_{\rm eff}$ active variables; letting $A$ denote the clause incidence matrix on those columns, the parity constraints define the affine subspace
\begin{equation}\label{eq:affine}
 \mathcal A=\{x\in\mathbb F_2^{n_{\rm eff}}:Ax=\ieq\},\qquad
 d=n_{\rm eff}-\operatorname{rank}_{\mathbb F_2} A .
\end{equation}
Because odd parity still admits $(1,1,1)$, we enforce the remaining at-most-one restriction by setting both partners of every true variable to zero in all incident clauses, which suffices at a complete assignment since parity already excludes $(0,0,0)$ and all weight-two assignments.

Rather than performing a single static parity reduction before search~\cite{lu}, we maintain this parity system dynamically in reduced row echelon form. Each branching decision $x_i=v$ adds a unit equation, and Gaussian elimination identifies newly determined variables whose implications are propagated to a contradiction or a fixed point. In any consistent state, every undetermined coordinate attains both values on the current affine space, so fixing one raises the rank by one and further propagation can only reduce the remaining dimension. Consequently, the initial nullity $d$ upper-bounds the branching depth along every search path (memory and per-node update cost are analyzed in Section~\ref{sec:results}).

\subsection{Lookahead and stopping rule}

We decompose the clause--variable incidence graph into connected components and solve each independently. At each node, we select up to 50 undetermined variables with the largest counts of open incident clauses (clauses lacking a true literal) and probe both truth values via failed-literal lookahead~\cite{heule}. If both probes fail, the node closes; if one fails, the opposite value is forced and candidate selection restarts. Once all probes succeed, we branch on the first candidate (ordered by decreasing open-clause count, then increasing variable index) that maximizes
\begin{equation}\label{eq:score}
 (1+N_0)(1+N_1),
\end{equation}
where $N_v$ counts all newly fixed variables, including the trial variable, after setting it to $v$. We explore value 1 before 0, count every visited node once (including rejected children and solved roots) and treat probes as internal node work, terminate a branch once all active variables in its component are determined, and verify every assembled assignment against the original clauses.

Let $F_i$ count the vertices visited by depth-first search through its first solution on component $i$, and let $W_i$ count the vertices of the complete search tree under the same branching and propagation rules. For a satisfiable formula we record the component totals
\begin{equation}\label{eq:counts}
 F=\sum_i F_i,\qquad d=\sum_i d_i .
\end{equation}
Whereas randomized path sampling can estimate full tree size beyond an observed run~\cite{treeest}, a first-solution prefix is selected by its stopping rule and can be exponentially smaller than the complete tree ($F_i\ll W_i$) even on a single connected component, as the following family demonstrates.

\subsection{An exact separation on connected formulas}\label{sec:family}

\begin{proposition}\label{prop:star}
For $k\geq 2$, consider $k$ clauses $z+x_i+y_i=1$, $1\leq i\leq k$, with all $2k$ peripheral variables distinct. The search of Section~\ref{sec:search} has dimension $k+1$, $2^k+1$ solutions, and a complete tree of $W=2^{k+1}+1$ vertices. Its first-solution count is $F=2$ when 1 is tried first and $F=k+2$ when 0 is tried first.
\end{proposition}

\begin{proof} 
The private columns give rank $k$. No root probe fails. The center occurs in every clause, hence is a candidate. Setting the center to 1 fixes all $2k+1$ variables and setting it to 0 fixes only the center, giving score $4k+4$. The analogous counts for a peripheral variable are three and one, scoring 8. Thus the center wins. Its 1-child is solved and its 0-child has $k$ independent pairs $x_i+y_i=1$. Each subsequent branch fixes exactly one pair and both choices survive. The resulting perfect subtree has $2^{k+1}-1$ vertices. The two traversal orders now give the stated counts.
\end{proof}

\begin{figure}[!htbp]
\centering
\includegraphics[width=.94\linewidth]{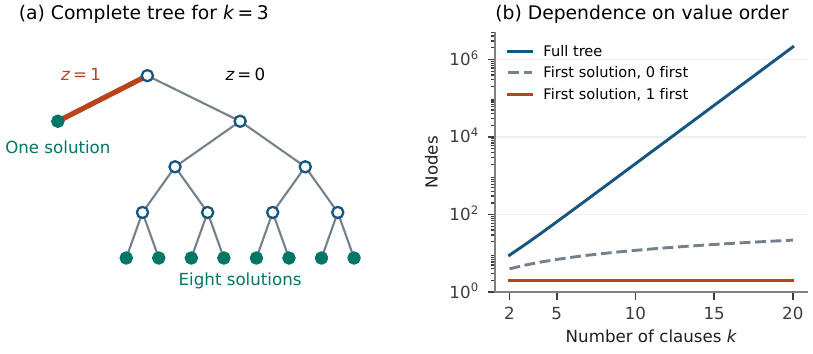}
\caption{Value order and tree size for Proposition~\ref{prop:star}. (a) Green vertices are satisfying leaves. The highlighted edge leads straight to the unique extension with $z=1$. (b) Both orders give the same complete tree. The number of nodes visited before success is constant for one order and linear for the other.}
\label{fig:star}
\end{figure}

Figure~\ref{fig:star} also illustrates why the complete tree size alone cannot predict witness-finding effort. Assigning unit resistance to every edge and grounding all satisfying leaves, a perfect binary tree of height $k$ with all leaves grounded has root resistance $r_k=(1+r_{k-1})/2=1-2^{-k}$ (with $r_0=0$), so the two branches at $z$ in parallel give
\begin{equation}\label{eq:res}
 R_{\rm root}=\frac{1+r_k}{2+r_k}=\frac{2-2^{-k}}{3-2^{-k}}.
\end{equation}
This resistance is independent of value order and stays bounded even as $W$ grows exponentially, yet the first traversal succeeds in just two visits under the 1-first rule (and a preprocessor eliminating peripheral pairs solves the formula outright), so $W$ imposes no nontrivial lower bound on $F$. Likewise, root resistance alone does not supply the subtree resistances required by a witness-finding bound~\cite{jarret}.

Reordering children conjugates the walk operator by a path permutation $\Pi$ preserving edges, depths, marks, and the root ($U'=\Pi U\Pi^\dagger$), because every local reflection below is child-order invariant. Hence both traversal orders yield identical quantum root responses even though $\sqrt{F}$ changes by a factor of $\sqrt{(k+2)/2}$, which only a prefix-based algorithm can exploit.

\subsection{Sampling, measurements, and notation}\label{sec:sampling}

Except in the five-density benchmark, we draw ordered triples of distinct variables independently and uniformly from $n$ indices, choosing the clause count by stochastic rounding of $0.626n$ with deterministic seeds tabulated in Appendix~\ref{app:7}. For SAT-conditioned archives we redraw at the fixed clause count until satisfiable (excluding screening costs, using MiniSat~\cite{minisat} via the PySAT~\cite{pysat} \texttt{minisat22} interface for the large archive and CaDiCaL 1.9.5~\cite{cadical} for the paired study), which yields a mixture of conditioned distributions. Throughout, we refer to satisfiable and unsatisfiable components as \emph{positive} and \emph{negative}, corresponding respectively to trees with marked leaves ($M>0$) and unmarked trees ($M=0$).

The empirical experiments separate three measurements: the detector study (Section~\ref{sec:tests}) keeps the largest component by clause count, conditions its negative subsets on that component alone, and evaluates complete size $W$, edge depth $D$, and ideal phase response $p_L$; the witness study (Section~\ref{sec:peel}) tracks total prefix $F$ and extension counts of one witness in the largest component; and the scaling study (Section~\ref{sec:results}) compares functions of $F$ and initial nullity $d$ against classical conflict counts. Only the detector study evaluates a quantum walk. Table~\ref{tab:notation} collects the recurring symbols used across all sections.

\begin{table}[!htbp]
\small
\centering
\caption{Summary of recurring notation across tree search, quantum walk detection, and scaling benchmarks.}\label{tab:notation}
\begin{tabular}{@{}lp{.77\linewidth}@{}}
\toprule
Symbol & Meaning\\
\midrule
$n,\ n_{\rm eff},\ d$ & Total variables, active variables in clauses, and initial $\mathbb{F}_2$ parity nullity (branching-depth bound)\\
$W,\ F,\ D,\ M$ & Complete tree vertices, first-solution DFS prefix vertices, tree depth in edges, and marked-leaf count\\
$h,\ R,\ a$ & Root weight $h>0$, effective resistance $R$ from root to marks, and $a=(1/h+1/R)^{-1}$\\
$w,\ \rho$ & Root spectral mass at eigenphase zero, $w=h/(h+R)$, and nonzero-phase mass $\rho=1-w$\\
$X,\ \mu,\ V$ & Inverse phase variable $X=\csc^2(\theta/2)$ given $\theta\neq 0$, its conditional mean $\mu$, and variance $V$\\
$T,\ B_K$ & Unmarked mean $T=1+h(W-1)$ and comb variance bound $B_K=hK(K-1)(4K+1)/3$ ($W=2K+1$)\\
$p_L,\ \widehat{p}_L,\ f_L$ & Ideal phase-estimation zero probability at length $L$, mean approximation $w+\rho f_L(\mu)$, and filter kernel\\
$\varepsilon,\ p_\varepsilon,\ p_*$ & False-positive target $\varepsilon\in(0,1)$, single-trial threshold $p_\varepsilon$, and 5\% target $p_*\approx 0.273779$\\
$P_0,\ P_{3/2},\ G_{q,p}$ & Prefix proxies $\sqrt{F}$ and $\sqrt{F}\,d^{3/2}$, and quantile-slope gap against the lowest CDCL slope\\
\bottomrule
\end{tabular}
\end{table}
\FloatBarrier

\section{From a complete tree to a phase probability}\label{sec:walk}

\subsection{An ideal finite-precision detector}
A quantum walk replaces unstructured search~\cite{grover} with local reflections on a graph~\cite{szegedy,magniez,apers}. On a single complete tree, let $r$ be the root, $M$ the number of satisfying leaves, and $h>0$ the root weight; on SAT formulas we set $h$ to the component's active variable count prior to peeling (the iterative removal of degree-one variable pairs defined in Section~\ref{sec:peel}), unless noted otherwise. At each unmarked vertex $v$ we reflect by $I-2|s_v\rangle\langle s_v|$ with
\[
 |s_v\rangle\ \propto\ |v\rangle+\alpha_v\sum_{u\ {\rm child\ of}\ v}|u\rangle,\qquad
 \alpha_r=\sqrt h,\quad \alpha_{v\ne r}=1 .
\]
Marked vertices act by the identity. The product $U=R_B R_A$ applies the even-depth reflections first, followed by the odd-depth ones, with $R_B$ fixing the root~\cite{mont}. We analyze any integer averaging length $L\ge1$, and in the numerical calibration we test $j=2,\ldots,10$ phase bits corresponding to $L=2^j$. The zero outcome of phase estimation~\cite{cleve} has probability
\begin{equation}\label{eq:phase}
 p_L=\left\|L^{-1}\sum_{t=0}^{L-1}U^t|r\rangle\right\|^2 .
\end{equation}
We compute $p_L$ by accumulating amplitudes in double precision, omitting the circuit cost of dynamically synthesizing search-tree adjacency from the formula (see Seidel et al.~\cite{seidel} for concrete backtracking circuits); Appendix~\ref{app:7} cross-checks~(\ref{eq:phase}) with an explicit phase register.

Following the $3/8$ threshold of Montanaro~\cite{mont}, we declare SAT upon observing at least 24 zero outcomes in 64 independent repetitions. With $Z\sim{\rm Binomial}(64,p_L)$, the false-positive and false-negative probabilities are $\Pr(Z\ge24)$ on UNSAT and $\Pr(Z<24)$ on SAT; unless another target is specified, a length passes on a negative tree when its false-positive probability is at most $5\%$, keeping the 24-of-64 vote rule fixed (see Brehm and Weggemans~\cite{brehm} for a broader study of walk parameters and repetition counts). A nonterminal test uses $64(L-1)$ controlled walks in the standard circuit, whereas a terminal root is decided classically with zero walk calls (at the cost of root propagation and probing).

\subsection{A common spectral representation}\label{sec:moment}

Write $U=\sum_\theta e^{i\theta}\Pi_\theta$ with $\theta\in(-\pi,\pi]$, assigning each eigenphase $\theta$ probability $\|\Pi_\theta|r\rangle\|^2$. Phase zero always yields outcome zero, whereas nonzero phases leak into outcome zero at finite precision. Setting $X=\csc^2(\theta/2)$ for $\theta\ne0$, letting $w$ be the root spectral mass at phase zero, and writing $\rho=1-w$, summing the geometric series in~(\ref{eq:phase}) gives
\begin{equation}\label{eq:filter}
 p_L=w+\rho\,\mathbb E f_L(X),\qquad
 f_L(x)=\frac{x}{L^2}\sin^2\!\left(L\arcsin x^{-1/2}\right),
\end{equation}
where all expectations of $X$ are conditional on $\theta\ne0$. Thus $w$ depends only on the walk, whereas $p_L$ also depends on the averaging length $L$. We call an unmarked vertex \emph{live} and assume the root is live (a marked root is decided immediately).

The key idea for computing this conditional distribution is a classical random walk with two absorbing exits. Ground all marked leaves and attach an extra boundary vertex $\sigma$ to $r$ by an edge of conductance $\gamma=1/h$, keeping unit conductance on original edges. Let $R$ be the effective resistance from $r$ to the marks without $\sigma$ ($R=\infty$ if $M=0$), set $a=(\gamma+1/R)^{-1}$, and let $u$ be the harmonic voltage with $u_r=1$ and $u=0$ on the boundary. Conditioning the classical walk to exit through $\sigma$ rather than a mark reweights each live edge by the product of its endpoint voltages without altering the symmetrized transition spectrum: writing $\pi(v)$ for the parent of $v$, assign incoming conductances
\begin{equation}\label{eq:cond}
 c_r=1/a,\qquad c_v=u_vu_{\pi(v)}\quad(v\ne r)
\end{equation}
on the live tree, where $c_r$ weights the extra edge. Define $S_v$ as the sum of conductances on live edges strictly below $v$ (including edges to its children and excluding its incoming edge). The weighted walk uses local columns proportional to $\sqrt{c_v}|v\rangle+\sum_{j\text{ child of }v}\sqrt{c_j}|j\rangle$.

\begin{theorem}\label{prop:moment}
On any finite rooted tree with an unmarked root, marks confined to leaves and $h>0$, the phase-zero mass is $w=h/(h+R)$, interpreted as zero for $R=\infty$. The conditional law of $X$ equals its root law on the unmarked weighted tree~(\ref{eq:cond}), whose phase-zero mass vanishes. In particular,
\begin{equation}\label{eq:mom}
 \mu=\mathbb E X=1+aS_r,\qquad
 V=\mathrm{Var}(X)=a\sum_{v\ne r\ {\rm live}} S_v(1+S_v/c_v).
\end{equation}
\end{theorem}

\begin{proof}
\emph{Step 1. Identify the spectral measure.} Consider the classical walk killed on reaching $\sigma$ or a mark. Let $\delta_i$ be the original total incident conductance including boundary edges, $\Delta=\mathrm{diag}(\delta_i)$, and $P$ the substochastic transition matrix on live vertices. In even--odd order write
\[
 \Delta^{1/2}P\Delta^{-1/2}=\begin{pmatrix}0&C\\C^{\mathsf T}&0\end{pmatrix},
 \qquad Q=CC^{\mathsf T},\qquad \eta=\gamma/\delta_r .
\]
Every live vertex can reach the boundary, so $0\le Q<I$. Let $\nu$ be the spectral law of $Q$ at its root coordinate $e_r$.

The two-reflection reduction~\cite{szegedy,magniez} takes a simple form here. Index the walk basis by incoming edges, with $e=|r\rangle$ on the extra edge. Conjugate $U$ by the diagonal matrix that reverses the sign of odd-depth coordinates. This fixes $e$ and preserves its spectral measure. Keep the notation $U$ in this basis and choose column signs with positive incoming entry. For the even and odd live column isometries $E,O$ one has $E^{\mathsf T}O=-C$, $O^{\mathsf T}e=0$, $E^{\mathsf T}e=\sqrt\eta\, e_r$. Put $G=EE^{\mathsf T}-OO^{\mathsf T}$. Then
\[
A=G^2=(2I-U-U^\dagger)/4,\qquad AE=E(I-Q).
\]
For any polynomial $g$ it follows that
\[
 \langle e,A g(A)e\rangle=\eta\langle e_r,g(I-Q)e_r\rangle .
\]
The last identity follows from $Ge=\sqrt\eta E e_r$ and commutation of $G$ and $g(A)$. On the $\theta$-eigenspace, $A$ has eigenvalue $\sin^2(\theta/2)$. The identity determines its spectral measure after multiplication by this eigenvalue. Dividing only away from zero and normalizing gives, for any set $B$ of support values,
\[
 \Pr\{X\in B\mid\theta\ne0\}
 =\frac{\eta}{\rho}\int_{\{z:\,(1-z)^{-1}\in B\}}\frac{d\nu(z)}{1-z}.
\]

\emph{Step 2. Condition on the exit edge.} The total nonzero-phase mass equals $\eta\sum_{k\ge0}(P^{2k})_{rr}$, the probability of exit through $\sigma$. At a live vertex $i$ that probability is $\rho u_i$, with $\rho=\gamma a$ by current balance at the root. Indeed, at the root, $\gamma(1-\rho)=\rho/R$ balances the current across the extra edge with that to the marks. This gives the stated $w=1-\rho$. For two live vertices the Doob transform for this exit event gives $P^\prime_{ij}=P_{ij}u_j/u_i$. At the boundary the exit event has probability one at $\sigma$ and zero at each mark, so the new probability of exit from $r$ to $\sigma$ per visit is $\eta/\rho$. As in the conductance interpretation of such transforms~\cite{doob}, the resulting walk has incoming conductances (\ref{eq:cond}) and degrees $\delta_i u_i^2$ by harmonicity, including the root by $1/a=\gamma+1/R$. In particular, for live $i,j$ the symmetrized matrix has entries
\[
 \frac{\sqrt{\delta_i u_i^2}\,P^\prime_{ij}}{\sqrt{\delta_j u_j^2}}
 =\frac{\sqrt{\delta_i}\,P_{ij}}{\sqrt{\delta_j}} .
\]
Thus $Q$ and $\nu$ are unchanged, while the exit factor becomes $\eta/\rho$. Applying the same spectral calculation on the live tree therefore gives precisely the conditional law.

\emph{Step 3. Extract the moments.} Let the exit time through $\sigma$ under this conditioning be $2N+1$. Since $(P^{2k})_{rr}=\int z^k\,d\nu(z)$, $N$ is a mixture of geometric laws $(1-z)z^k$ with mixing measure $\eta\,d\nu(z)/[\rho(1-z)]$. Given $X=1/(1-z)$, the conditional mean and variance of $N$ are $X-1$ and $X(X-1)$. Taking total expectation and total variance gives
\begin{equation}\label{eq:geo}
 \mathbb E N=\mu-1,\qquad \mathrm{Var}(N)=\mu^2-\mu+2V .
\end{equation}
In the transformed chain, for a live vertex $v$, let $H_v(t)$ generate the number of step pairs before the final step in the first passage from $v$ to its parent. Conditioning on the first move gives
\[
 H_v(t)=\frac{c_v}{c_v+\sum_{j\text{ child of }v}c_j(1-tH_j(t))}.
\]
Writing $m_v=H_v'(1)$ and $b_v=H_v''(1)+m_v-m_v^2$ for its mean and variance, differentiation gives $m_v=S_v/c_v$ by induction and
\[
 c_v(b_v-m_v-m_v^2)=\sum_{j\text{ child of }v}c_j(b_j+m_j+m_j^2).
\]
Subtracting the child terms $c_j(b_j-m_j-m_j^2)$ and summing over the tree leaves $c_r(b_r-m_r-m_r^2)=2\sum_{v\ne r}c_vm_v(1+m_v)$. Substitution into (\ref{eq:geo}) proves (\ref{eq:mom}).
\end{proof}

Magniez et al.~\cite{mnrsht} used spectral random variables to relate classical and quantum hitting times. Here the choice of initial state and conditioning determines the factor $1/(1-z)$ in the root measure. The overlap is consistent with electrical-flow results~\cite{belovs,piddock,elfs,trans}. The escape time in Apers and Piddock~\cite[Lemma 4]{elfs} on the augmented network is $2\mu-1$. Classical tree passage-time variances~\cite[Theorem 5.20]{aldous} and hitting-time moment recursions~\cite{palacios} provide direct precedents. In the unweighted, unmarked case the classical passage-time identity already supplies the variance of the exit time. Our construction identifies the entire conditional root law for $X$ with a law on the weighted live tree. Equation~(\ref{eq:geo}) then separates the spectral variance from fluctuations of the geometric waiting time. Appendix~\ref{app:4} gives a Green matrix derivation and develops the Chebyshev representation of the finite response (cf.\ related Chebyshev walk expansions~\cite{fast}). The subtree sums cost linear arithmetic work once the tree is known.

\subsection{Shared paths and a sharp size bound}

For an unmarked tree the first moment loses all dependence on branching, while the variance measures how long paths from the root stay together. Without marks $a=h$, every live potential is one and $S_v=s_v-1$ for subtree size $s_v$. Let $\ell(i,j)$ be the depth of the lowest common ancestor. Then
\begin{equation}\label{eq:unmarked}
 \mu=T=1+h(W-1),\qquad
 V=h\sum_{v\ne r}s_v(s_v-1)=h\sum_{i\ne j}\ell(i,j),\qquad V/T^2\le D/h .
\end{equation}
Each ordered pair of distinct vertices, including internal vertices, contributes once per shared nonroot ancestor, counting a vertex as its own ancestor. At most $(W-1)^2$ pairs contribute, each by at most $D$. The mean also follows from Montanaro's negative-case vector~\cite{mont}. Lemma 21 of the extended version of Ambainis and Kokainis~\cite{ak} gives a matrix with entries equal to $\ell(i,j)$ plus a constant. Related ancestral and cophenetic quantities use leaf pairs~\cite{ancestral,mir}.

\begin{corollary}\label{cor:comb}
If every internal vertex has two children and $W=2K+1$, then
\begin{equation}\label{eq:comb}
 V\le(a/h) B_K,\qquad B_K=hK(K-1)(4K+1)/3 .
\end{equation}
An unmarked tree with at least one leaf child at every split attains equality.
\end{corollary}
\begin{proof}
Potentials decrease weakly along live paths, so $S_v\le c_v(s_v-1)$ for live $v\ne r$ and $c_v\le1$. Thus $V\le a\sum_{v\ne r}s_v(s_v-1)$ on the original tree. A subtree with $j$ internal vertices contributes $g(j)=2j(2j+1)$ at its root in this sum. The increasing increments of $H_j=\sum_{i=1}^j g(i)$ give $H_b+H_c\le H_{b+c}$. Induction bounds the sum including a subtree root by $H_j$. Dropping the global root gives $H_{K-1}=B_K/h$ for $K\ge1$, attained by a comb. A singleton has variance zero.
\end{proof}
For an unmarked full binary tree with $l_v$ leaves below $v$, $s_v=2l_v-1$. Thus $V/h$ is a sum of $(2l_v-1)(2l_v-2)$ over internal vertices, less the fixed root term. The extremal results of Fischer et al.~\cite[Proposition 3.15 and Theorem 3.17]{balance} apply directly. The comb maximizes this sum and recursively splitting the leaf counts as evenly as possible minimizes it, uniquely up to child exchanges. Appendix~\ref{app:4} gives the minimum value recursively.
\subsection{Prediction at finite precision}

Define
\begin{equation}\label{eq:predict}
 \widehat p_L=w+\rho f_L(\mu).
\end{equation}
In the unmarked case this uses just $W,h$. With marks, both $w$ and $\mu$ depend on geometry. The following estimate isolates the role of the remaining variance.

\begin{theorem}\label{thm:uniform}
With $w,\rho,\mu,V$ as in Theorem~\ref{prop:moment}, for every integer $L\ge1$ and $\mu\ge4$,
\begin{equation}\label{eq:uniform}
 |p_L-\widehat p_L|\le \rho\min\{1,\mu/L^2,V/\mu^2\}.
\end{equation}
The coefficient one on $V/\mu^2$ cannot be decreased, even for unmarked full binary trees at any fixed even $L$. For $\mu<4$ omit the variance term. For even $L$ one can replace the first entry by $1-1/\mu$ at every mean.
\end{theorem}
\begin{proof}
Both $\mathbb E f_L(X)$ and $f_L(\mu)$ are in $[0,\min(1,\mu/L^2)]$. For even $L$, $|\sin(L\phi)|\le (L/2)\sin(2\phi)$ for $\phi=\arcsin x^{-1/2}$, so $f_L(x)\le1-1/x$ and concavity gives the improvement.

For the variance term take the tangent $\Lambda(y)=f_L(\mu)+\mu f'_L(\mu)(y-1)$. Bounding the departure from a tangent by a quadratic is a general method for expectation gaps~\cite{liao}, but the oscillations of this filter require the uniform pointwise estimate
\begin{equation}\label{eq:tangent}
 |f_L(\mu y)-\Lambda(y)|\le (1-y)^2,\qquad y\ge1/\mu,\quad\mu\ge4 .
\end{equation}
Lemma~\ref{lem:tangent} in Appendix~\ref{app:4} proves~(\ref{eq:tangent}): above $y=1/2$ a curvature bound suffices, while below $1/2$ we use the roots of the squared Chebyshev polynomial to express a product as a Bernoulli generating function where its factors are nonnegative and bound the remaining oscillations directly. Now $\mathbb E \Lambda(X/\mu)=f_L(\mu)$, since $\mathbb E(X/\mu)=1$. The triangle inequality gives
\[
 \big|\mathbb E f_L(X)-f_L(\mu)\big|
 \le \mathbb E\big|f_L(X)-\Lambda(X/\mu)\big|
 \le \mathbb E(1-X/\mu)^2=V/\mu^2 .
\]
Multiplication by $\rho$ proves the variance bound. This argument works for any law on $[1,\infty)$ with the stated mean and finite variance.

For sharpness take the perfect seven-vertex unmarked tree. Then $T=1+6h$, $V=12h$. On the symmetric even space spanned by the root and the normalized sum of leaves, $Q$ is the outer product of $(\sqrt{2h/[3(1+2h)]},\sqrt{2/3})^{\mathsf T}$ with itself. The resulting $X$ has support $1,T+2$, with mass $2/(T+1)$ at 1 by its mean. For $L=2$, $f_2(x)=1-1/x$, which yields the explicit ratio
\[
 \frac{T^2}{V}\big|p_2-f_2(T)\big|
 =\frac{T^2}{2(T-1)}\left(\frac{3}{T+2}-\frac1T\right)=\frac{T}{T+2}.
\]
More generally, for fixed even $L$, $f_L(1)=0$ and $f_L(x)$ is a polynomial in $1/x$ with constant term one. Thus $f_L(T+2)-f_L(T)=O(T^{-2})$ and the absolute error is $2/T+O(T^{-2})$. Dividing by $V/T^2$ gives a ratio tending to one as $h\to\infty$.
\end{proof}

At $V=0$ the approximation $\widehat{p}_L$ is exact for every mean, and~(\ref{eq:unmarked}) implies uniform convergence in $L$ whenever $D/h\to0$ and $T\to\infty$. Note that the sharpness proof allows $h$ to grow independently of tree size for a uniform probability bound rather than at a fixed decision threshold.

\subsection{Calibration of the detector}

Because $f_L\ge0$, marked trees enjoy a length-independent floor whereas unmarked trees obey an inverse-square envelope:
\begin{equation}\label{eq:envelope}
 M>0:\quad p_L\ge h/(h+R),\qquad M=0:\quad p_L\le T/L^2 .
\end{equation}
Choosing $h\ge D$ guarantees $R\le D\le h$ along a path to any solution, giving $p_L\ge1/2$ on SAT (false-negative probability at most $0.0164$), and choosing $L\ge L_{\rm suf}=2\sqrt T$ gives $p_L\le1/4$ on UNSAT (false-positive probability at most $0.0181$). Doubling $L$ applies the contraction $(I+U^L)/2$ to the average in~(\ref{eq:phase}), so $p_L$ is nonincreasing on any dyadic grid. On an unmarked tree this contraction is strict ($p_{2L}<p_L$ whenever $p_L>0$), because there is no zero-phase root mass and every nonzero eigenphase contributing positively at $L$ satisfies $\sin(L\theta/2)\ne0$, so doubling multiplies its contribution by $\cos^2(L\theta/2)<1$. Precise rejection on negative trees is therefore the binding constraint missed by a SAT-only calibration.

\section{What the moments determine}\label{sec:certification}

Consider an unmarked nonterminal tree, and let $p_*$ solve $\Pr\{\mathrm{Binomial}(64,p_*)\ge24\}=0.05$ (exact rational evaluation brackets $p_*$ between $0.27377933501447$ and $0.27377933501448$). Given any valid error bound $e_L$ for~(\ref{eq:predict}), the smallest passing length $L\in\{4,8,\ldots,1024\}$ is certified by the pair of inequalities
\begin{equation}\label{eq:grid}
 f_L(T)+e_L\le p_*,
 \qquad f_{L/2}(T)-e_{L/2}>p_*\quad\text{if }L>4 .
\end{equation}
The first inequality guarantees that $L$ meets the 5\% false-positive target, while the second rules out $L/2$ and, by monotonicity under doubling, every shorter grid length; when either inequality fails, the test withholds a certificate. With $e_L=B_K/T^2$ and $T\ge4$, (\ref{eq:grid}) certifies the exact minimum length for every unmarked full binary tree of that size and root weight.

\subsection{Using only an upper limit on size}\label{sec:limit}

\begin{corollary}\label{cor:limit}
Fix $h\ge3/2$, positive integers $J,L$ and $1/4\le q<1$. Write $T_j=1+2hj$. If
\[
 f_L(T_J)+B_J/T_J^2\le q ,
\]
then $p_L\le q$ for every unmarked full binary tree with $1\le K\le J$ internal vertices.
\end{corollary}
\begin{proof}
If $T_K\le qL^2$, (\ref{eq:envelope}) suffices. Otherwise put $\phi=\arcsin(T^{-1/2})$ for $T_K\le T\le T_J$. Then $L\phi\le\pi L/(2\sqrt T)<\pi$. On this interval $f_L(T)=[\sin(L\phi)/(L\sin\phi)]^2$ is nondecreasing in $T$, since $z\cot z$ decreases on $(0,\pi)$ and hence $L\cot(L\phi)\le\cot\phi$. Also
\[
 B_j/T_j^2=(h/3)(4j+1)(1-1/j)\,[j/(1+2hj)]^2
\]
is nondecreasing for $j\ge1$. Since $T_1\ge4$, Theorem~\ref{thm:uniform} gives the claim.
\end{proof}

Thus the endpoint test at $q=p_*$ suffices without assuming monotonicity of the actual phase probabilities across trees.

\subsection{Limits of prediction from finitely many moments}

Moment matching for general probability measures is closely related to polynomial approximation~\cite{wu}. For $L\ge2$, $f_L$ is a polynomial in $1/x$, whereas the available moments here are positive powers of $X$, and the measures we consider must arise from walks on full binary trees. Benjamini et al.~\cite{bat} constructed rooted trees with identical return distributions, which in our setting would give identical responses at every length. Here we instead require agreement of a finite list of root moments together with a discrepancy in the probability of a specified measurement.

\begin{theorem}\label{thm:finite}
For any prescribed moment order $m\ge1$, choose an integer $s\ge1$ with $b=2^s>m$ and fix $h>0$. There are two full binary trees of size $3b^2+2b+1$ and depth $2s+b+2$ with the same $w$ and the same first $b-1$ conditional moments of $X$. Their $p_L$ agree at all positive integer lengths $L<4b$ and satisfy $p_{4b}^A<p_{4b}^B$ at the dyadic length $4b$, with the ordering in the construction below. This holds both without marks and with a single marked leaf adjacent to the root.
\end{theorem}
\begin{proof}
The proof compares two expansions of the same generating function. Unlike the normalized passage functions $H_v$ of Theorem~\ref{prop:moment}, the following function has total mass $H(1)=\rho$. For the original killed walk let $H(t)$ put the unconditional probability of exit through $\sigma$ at time $2j+1$ on $t^j$. The geometric mixture in Theorem~\ref{prop:moment} and the Chebyshev expansion of Appendix~\ref{app:4} give
\begin{align}
 H(1+u)&=\rho\,\mathbb E[1/(1-u(X-1))],\qquad u\ \text{near }0,\label{eq:one}\\
 p_L&=1-\sum_{j=0}^{L-2}q_j[t^j]H(t),\qquad
 \sum_jq_jz^j=\frac{1-\mathsf U_{L-1}(\sqrt z)^2/L^2}{1-z}\quad(L\ge2).\label{eq:zero}
\end{align}
Here $\mathsf U_k$ is the Chebyshev polynomial of the second kind, so $q_{L-2}=4^{L-1}/L^2$. Thus derivatives at one encode the mass and inverse moments while coefficients at zero control the short responses.

Write $(A,B)$ for a split. For passage up the incoming unit edge before hitting any mark, live and marked leaves give 1 and 0, respectively, and summing failed excursions before the upward step yields
\[ H_{(A,B)}=1/[3-t(H_A+H_B)],\qquad H_{\rm root}=1/[1+h(2-t(H_A+H_B))], \]
where only the final root uses the second formula. The construction exploits a symmetric pairing identity: combining two subtrees as $((A,A),(B,B))$ versus $((A,B),(A,B))$ squares the difference $H_A-H_B$ in the numerator, doubling its vanishing order at $t=1$ (matching twice as many inverse moments) while pushing its leading mismatch at $t=0$ to greater depth. Starting from a live leaf $A$ and a two-leaf split $B$, iterate
\[ A'=((A,A),(B,B)),\qquad B'=((A,B),(A,B)). \]
For $a=H_A$, $d=H_B$ and $D_{xy}=3-t(x+y)$ we have
\[ D_{aa}^{-1}+D_{dd}^{-1}-2D_{ad}^{-1}=\frac{2t^2(a-d)^2}{D_{aa}D_{dd}D_{ad}} . \]
The outer split multiplies this by $t$ and divides by two more denominators, all of which are positive at $t=0$ and $t=1$. The vanishing orders of $H_A-H_B$ at $t=1$ and $t=0$ therefore evolve as $i\mapsto2i$ and $j\mapsto2j+3$. Starting from $H_A-H_B=1-1/(3-2t)$ (orders 1 at one and 0 at zero), $s$ iterations yield orders $b$ and $3b-3$. After one iteration each tree has 11 vertices and depth 3, and each subsequent step maps a common size $W$ to $4W+3$ and adds two levels, giving size $3b^2-1$ and depth $2s+1$.

Add $b+1$ successive ancestors, each with a new left leaf. Only the last such leaf may be marked. Each step preserves the order at one and raises the order at zero by one. Thus $H_A-H_B$ for the final pair first differs at coefficient $4b-2$. The order at one remains $b$. In~(\ref{eq:one}), the constant terms therefore give equal $\rho>0$, and coefficients of $u^j$ give equal $\mathbb E[(X-1)^j]$ for $1\le j<b$. By the binomial formula, the corresponding raw moments agree as well. Moreover, the first unequal coefficient of $H_A-H_B$ is positive, since the first replacement squares the difference and every subsequent leading factor is positive, so the minus sign and $q_{L-2}>0$ in~(\ref{eq:zero}) give $p_{4b}^A<p_{4b}^B$. All shorter responses coincide, including $p_1=1$.
\end{proof}

Appendix~\ref{app:7} gives the signed gap in closed form. Its magnitude decays exponentially in $b$. A nonzero probability gap by itself does not imply different decisions. To place a prescribed threshold inside the gap, we vary the common root weight.

\subsection{A one-bit difference at a prescribed risk}\label{sec:risk}

For any false-positive target $\varepsilon\in(0,1)$, let $p_\varepsilon$ be the unique solution of
$\Pr\{\operatorname{Binomial}(64,p_\varepsilon)\ge24\}=\varepsilon$, which exists because the binomial tail is continuous and strictly increasing. For a nonterminal unmarked tree, define the minimum passing length on an unbounded dyadic grid by
\[
 L_{\min}(\varepsilon,h)=\min\{2^j:j\ge2,\ j\in\mathbb Z,\ p_{2^j}(h)\le p_\varepsilon\},
\]
which is nonempty by~(\ref{eq:envelope}) (the numerical experiments in Section~\ref{sec:tests} truncate this grid at $L=1024$).

\begin{corollary}\label{cor:risk}
Fix any integer $m\ge1$ and any $\varepsilon\in(0,1)$. Choose $b=2^s>m$ as in Theorem~\ref{thm:finite}. For its two unmarked trees there exists a common real root weight $h>0$ such that the first $m$ moments of $X$ agree and
\[
 L_{\min}^A(\varepsilon,h)=4b,\qquad L_{\min}^B(\varepsilon,h)=8b .
\]
Thus the required numbers of phase bits differ by exactly one.
\end{corollary}
\begin{proof}
Write $L=4b$. For every $h>0$, Theorem~\ref{thm:finite} gives $p_L^A(h)<p_L^B(h)$, so $p_L^B(h)>0$. Strict contraction under doubling on an unmarked tree gives $p_{2L}^B(h)<p_L^B(h)$. Set
\[
 g(h)=\max\{p_L^A(h),p_{2L}^B(h)\},
 \qquad u(h)=\tfrac12\big(g(h)+p_L^B(h)\big).
\]
Then $g(h)<u(h)<p_L^B(h)$. All three probabilities are continuous in $h$, since the root reflection and each finite walk average are continuous. As $h\downarrow0$, the even reflection at the root tends to a sign flip on $|r\rangle$ and the odd reflection fixes it, so every even-length average of the limiting root orbit vanishes. As $h\to\infty$, the normalized root column becomes orthogonal to $|r\rangle$ in the limit, so the limiting walk fixes $|r\rangle$. Thus $u(h)$ tends to zero and one at the two ends, respectively.

By continuity some $h>0$ satisfies $u(h)=p_\varepsilon$. At this weight both A at $L$ and B at $2L$ pass strictly, while B at $L$ fails. At $L/2$ the trees have identical probabilities, at least $p_L^B(h)>p_\varepsilon$, and monotonicity under doubling rules out all earlier lengths. The moment equalities hold at every common weight.
\end{proof}

The proof requires no monotonicity in $h$, though the resulting common weight depends on both $m$ and $\varepsilon$ and need not satisfy $h\ge D$ (the condition guaranteeing a simultaneous marked-tree floor). Because the probability gap decays exponentially with $m$, the construction yields no uniform separation margin across orders; Appendix~\ref{app:7} gives exact rational checks at the 5\% target.

\subsection{An integer-weight example with two matching moments}

\begin{figure}[!htbp]
\centering
\includegraphics[width=.92\linewidth]{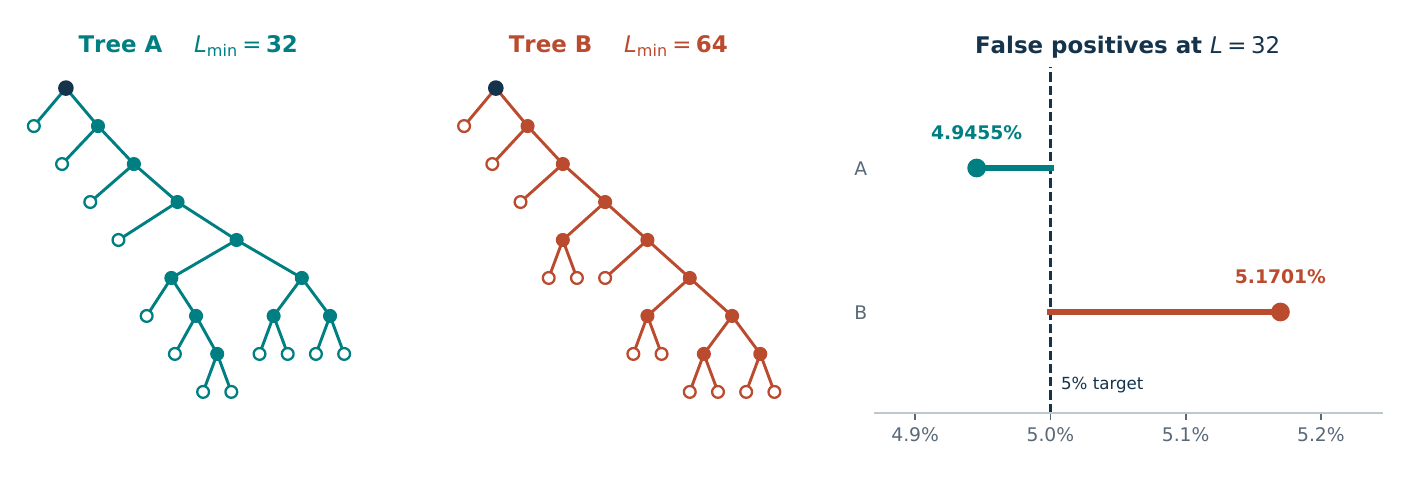}
\caption{Two unmarked binary trees with the same first two inverse moments. Open circles denote leaves. At $L=32$ the respective 64-trial risks are 4.94548\% and 5.17006\%. The dashed line marks the 5\% risk target.}\label{fig:boundary}
\end{figure}

To complement Corollary~\ref{cor:risk} with an integer weight $h\ge D$ and a readily visible risk separation, Figure~\ref{fig:boundary} exhibits two abstract 23-vertex trees found by searching over full binary shapes. Both share $W=23$, $D=8$, $h=13$, $M=0$, $\mu=287$ and $V=17758$, while their third moments are 35133125 and 35149921. At $L=32$ their zero probabilities straddle the threshold ($0.273493490<p_*<0.274656051$), whereas both fail at $L=16$ and pass at $L=64$; consequently tree A requires five phase bits ($64\times31$ controlled walks) while tree B requires six ($64\times63$).

\section{Tests on search trees and SAT components}\label{sec:tests}

Before applying the framework to SAT search trees, we validated the walk and spectral formulas independently against explicit linear-algebraic and register simulations. Across 61524 explicit reflection-matrix checks (including all leaf markings of ordered full binary trees on 3 to 13 vertices at three root weights), the largest Wasserstein distance between the original and weighted folded phase laws was below $6.56\times10^{-14}$ radians, and 1596 explicit phase-register simulations matched~(\ref{eq:phase}) to within $3.80\times10^{-14}$. Appendix~\ref{app:7} details these validation suites alongside exact rational checks of the finite-moment constructions, five-density benchmarks, and reversible parity-update tests.

\subsection{Marked components and the effect of geometry}

Drawing 200 unfiltered instances at each of $n=12,18,24,30,42,60$ (Appendix~\ref{app:7}) yields 1200 inputs, from which we retain the component with the most clauses (breaking ties by first occurrence). The six search configurations in Table~\ref{tab:marked} share these inputs: without lookahead we branch on the undetermined variable in the most open clauses (breaking ties by index), and direct propagation uses exact-one clauses alone. CaDiCaL verifies every satisfiability label and an Algorithm~X--style exact-cover recursion~\cite{knuth} confirms every solution count. Reversing value order on every tenth input changes $F$ in 349 of 720 runs yet shifts $p_L$ by at most $1.2\times10^{-16}$, confirming child-order invariance of the walk spectrum.

With parity and lookahead, all 1026 positive components satisfy $W=2M-1$: even though the largest tree reaches 3135 vertices, every run finds a solution within $F\le9$ nodes and achieves $p_L>0.909$. Both lookahead methods reject all 174 negative components at the root, whereas direct propagation alone leaves 144 of 174 above the 5\% false-positive risk at $L=16$, falling to 35 at $L=32$ and zero at $L=128$.

\begin{figure}[!htbp]
\centering
\includegraphics[width=.96\linewidth]{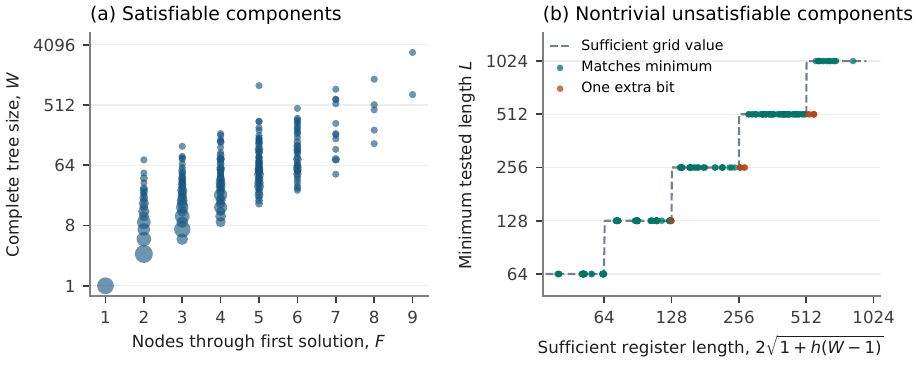}
\caption{Complete trees with parity and lookahead. (a) Larger markers indicate more observations at a given pair of counts. (b) The separate negative sample excludes terminal roots. The dashed line rounds $L_{\rm suf}$ up to a power of two. Each point gives the smallest tested $L$ with false-positive probability at most 5\%. Coincident points overlap.}
\label{fig:walk}
\end{figure}

Adding the mean-based correction in~(\ref{eq:predict}) to the phase-zero floor $w$ reduces mean absolute error in every row of Table~\ref{tab:marked}. Under parity with lookahead, per-tree error decreases on 701 of 930 nonterminal positive trees, rises on 98, and ties within $10^{-10}$ on 131; because none of these 930 trees reaches $\mu\ge4$, the small errors are governed by the small residual mass $\rho$ and the even-length envelope rather than by the variance term of Theorem~\ref{thm:uniform}.

\begin{table}[!htbp]
\small
\centering
\caption{Nonterminal marked components across six searches on the same inputs. Errors are mean absolute differences from the ideal response, averaged over nine lengths and then over trees. The final two columns count trees. Peeling retains the original root weight.}\label{tab:marked}
\begin{tabular*}{.97\linewidth}{@{\extracolsep{\fill}}lrrrrr@{}}
\toprule
Search & Trees & Error of $w$ & Error of $\widehat p_L$ & $\mu\ge4$ & $V=0$\\\midrule
Direct propagation &1026&0.003654&0.000676&578&18\\
Parity propagation &959&0.001158&0.000227&230&195\\
Direct with lookahead &930&0.000194&0.000121&1&280\\
Parity with lookahead &930&0.000190&0.000119&0&284\\
Direct with lookahead, peeled &863&0.000143&0.000081&0&386\\
Parity with lookahead, peeled &863&0.000141&0.000077&0&389\\
\bottomrule
\end{tabular*}
\end{table}

\subsection{Prediction on negative components}

To test nontrivial rejection, we assembled an exploratory sample consisting of the first 100 UNSAT largest components (by CaDiCaL) at each of $n=120,240,400,600,1000$ (Appendix~\ref{app:7}). Parity with lookahead leaves respectively 0, 6, 51, 94, and 100 nonterminal trees. Of these 251 trees, 208, 124, 83, 15, and 0 exceed the 5\% false-positive target at $L=64,128,256,512,1024$, where $L=1024$ requires 65472 controlled walks per nonterminal test. Rounding the sufficient value $L_{\rm suf}$ up to a power of two matches the exact minimum passing length in 239 cases and overshoots by one bit in 12 (Figure~\ref{fig:walk}); setting $h$ to the component parity nullity instead yields 231 matches, 20 one-bit overshoots, and a maximum required length of 512. Because complete traversal on negative components gives $F=W$ and these sizes are known retrospectively, this experiment tests precision prediction given $W$ rather than the cost of discovering a size bound.

Formulating the unmarked approximation~(\ref{eq:predict}) after examining these first two samples (and choosing the smallest $L$ whose binomial tail at $\widehat p_L$ is at most 0.05) recovers the exact minimum length on all 251 nonterminal lookahead trees. Under direct propagation without lookahead, however, the same rule underestimates the minimum by one bit on 4 of the 174 negative trees (where $D/h$ reaches 0.333 and the largest probability error reaches 0.0810), illustrating that the point approximation lacks a general one-sided guarantee.

\paragraph{Held-out prediction.} Fixing the unmarked predictor~(\ref{eq:predict}) in advance, we drew the first 50 UNSAT largest components at each of $n=700,900,1100$ under parity with lookahead (Appendix~\ref{app:7}). Excluding one terminal root, across the remaining 149 trees and nine grid precisions the mean absolute error in $p_L$ was 0.00102 (maximum 0.00496, with $D/h<0.0198$), and the predicted minimum matched the simulated minimum on all 149 trees across lengths 64 to 1024. The certification bounds below were developed retrospectively on this same held-out set.

\subsection{Certification from size and root weight}

While the prediction rule evaluates $f_L(T)$ alone, a certificate must also rule out any error large enough to flip either inequality in~(\ref{eq:grid}). All 149 nonterminal held-out trees satisfy $T\ge12$. Table~\ref{tab:holdout} compares three error allowances: knowing the exact variance $V$ certifies 148 of the 149 minima directly, using only size and root weight via the comb bound $B_K/T^2$ certifies 145, and doubling that allowance drops the count to 141.

\begin{table}[!htbp]
\small
\centering
\caption{Nonterminal negative holdout. MAE averages nine lengths. Match counts compare predicted and simulated minima. The next three columns count two-sided certificates with the indicated allowance. The last uses only size and weight, including the four local refinements.}
\label{tab:holdout}
\begin{tabular*}{.98\linewidth}{@{\extracolsep{\fill}}rrrrrrrr@{}}
\toprule
$n$ & Trees & MAE & Match & $D/h$ & $V/T^2$ & $B_K/T^2$ & Refined\\
\midrule
700 &49&0.00085&49&48&49&49&49\\
900 &50&0.00107&50&46&49&47&50\\
1100&50&0.00113&50&49&50&49&50\\
\midrule
All&149&0.00102&149&143&148&145&149\\
\bottomrule
\end{tabular*}
\end{table}

In each of the four remaining size-only cases, one comparison lies close to the risk threshold. For those specific $(T,L)$ pairs we certify
\begin{equation}\label{eq:local}
 |f_L(Ty)-\Lambda(y)|\le (y-1)^2/4,\qquad y\ge1/T ,
\end{equation}
where $\Lambda$ is the tangent in Theorem~\ref{thm:uniform}. On $y\le1/4$ we use $0\le f_L(Ty)\le Ty/L^2$, while on $y\ge1/4$ setting $t=1/y$ makes $t^2 f_L(T/t)$ a polynomial by the doubling identity for squared sine. Subtracting $t^2 \Lambda(1/t)$ leaves a double zero at $t=1$; after dividing by $(1-t)^2$, we verify two polynomial inequalities on $[0,4]$ via exact integer coefficient signs after a M\"obius change of variable (Appendix~\ref{app:1}).

Averaging~(\ref{eq:local}) permits the tighter allowance $e_L=B_K/(4T^2)$ on those four pairs, leaving a minimum margin above $1.75\times10^{-4}$ and completing all 149 shape-independent certificates (each valid at its certified $(T,L)$ pair).

Corollary~\ref{cor:limit} extends the unrefined upper tests to all smaller nonterminal sizes. Across all 144 distinct size--weight pairs (including the four refined cases), we verified every smaller odd size down to $W=3$ at the selected length: 2788 of 2790 comparisons follow directly from the envelope $T/L^2$ and the remaining two from~(\ref{eq:uniform}). Failure at the preceding grid length for the largest size then certifies minimality of a single precision covering the entire size range, given the enumerated upper limit.

To compare walk counts on an equal footing at the same 5\% risk target, rounding $2\sqrt T$ up to a power of two matches 133 of the 149 minima (4209344 controlled walks in total), whereas rounding the risk-matched envelope $\sqrt{T/p_*}$ matches 139 (4078272 walks) against 3975872 walks at the certified minima. That 2.51\% reduction excludes the cost of obtaining $W$, which by full enumeration on a negative tree would already decide the instance.

\subsection{A test across five clause densities}

To test how far this agreement extends across regimes, we drew 3000 additional unscreened formulas across six sizes ($n=18$ to $48$) and five clause densities ($0.50$ to $0.75$). Among the 678 negative largest components, direct propagation yields 675 correct predictions of the minimum length. All three misses occur at different densities on the same 11-vertex comb with $h=30$: at $L=32$ the mean approximation is $0.272320<p_*$, whereas the exact response $0.278316$ carries a 5.927\% false-positive risk and requires $L=64$. In each case the error bound flags the comparison as inconclusive, so none of the misses contradicts a certificate. Parity alone matches all 159 nonterminal negative cases, while both lookahead rules reject all 678 negative components at the root and thus provide no additional nonterminal rejection test at these small sizes.

On positive nonterminal components, the mean-based correction improves mean absolute error under all four search configurations. With parity and lookahead, peeling (Section~\ref{sec:peel}) reduces $V$ on 1254 paired trees, leaves it unchanged on 704, and increases it once despite dropping size from 19 to 11 vertices; prediction error rises on 160 pairs.

Finally, this panel shows that the lower cutoff on $\mu$ in Theorem~\ref{thm:uniform} is necessary even on satisfiable trees: a seven-vertex parity tree with four marked leaves and $h=12$ has $\mu=409/328$, and at $L=4$ its exact normalized error $\mu^2|p_L-\widehat p_L|/(\rho V)$ exceeds 1.73 (Appendix~\ref{app:4}), ruling out a uniform constant of one across all means (finding the sharpest cutoff below four remains open).

\subsection{Can a partial traversal supply the limit?}

Suppose $N$ vertices have been processed outside disjoint unresolved subtrees whose roots form a frontier $\mathcal F$, with parity dimension $d_v$ after successful propagation at each $v\in\mathcal F$. With two-sided lookahead on a negative instance,
\begin{equation}\label{eq:front}
 W\le U_{\max}=N+\sum_{v\in\mathcal F}(2^{d_v-1}-1),
\end{equation}
because every rejected leaf enters with at least four affine points and distinct leaves have disjoint entry spaces (Appendix~\ref{app:5}); the ceiling is needed only under the negative hypothesis because the marked floor holds independently whenever $h\ge D$.

In practice, however, residual dimension alone produces a very loose bound. On the 149 held-out trees, median $\log_2(U_{\max}/W)$ is 183.245 after root probing and still 176.146 after expanding through depth 3 among the 127 unfinished trees; in addition, a connected unpeeled family in Appendix~\ref{app:5} has $W=3$ despite unbounded residual dimension. Thus our certificates characterize what a valid size limit permits rather than supplying a cheap method to obtain that limit.

\section{What a first solution leaves unexplored}\label{sec:peel}
\subsection{Peeling and conditional counts}

Unlike locked constraint problems that exclude degree-one variables to suppress local transitions between solutions~\cite{locked}, our random positive 1-in-3 SAT ensemble contains many degree-one variables. Standard SAT preprocessing eliminates variables while preserving satisfiability~\cite{een}, whereas model counting tracks how many extensions each reduction represents~\cite{dahllof}. Here we apply a simple local reduction to measure both effects simultaneously.

Whenever a clause $x+y+z=1$ contains two degree-one variables $x$ and $y$, deleting it preserves satisfiability: after solving the remaining formula, setting $(x,y)=(1-z,0)$ always extends the assignment, and the pair $(x,y)$ may freely swap values whenever $z=0$. Iterating this deletion in queue order leaves a reduced \emph{core} (which may still contain single degree-one variables), and reconstructing in reverse order sets any remaining free anchor to zero. Unique-variable elimination has precedents in exact satisfiability~\cite{byskov}, and our weighted update below combines the two-singleton merge of Hoi et al.~\cite{hoi} with the complementary relation between the merged pair and the remaining literal $z$; we use the resulting weights to lower-bound the complete search-tree size from a single observed witness.

Initializing $w_v(0)=w_v(1)=1$ for every variable, each deletion absorbs the two private variables into their anchor $z$ via
\begin{align}
 w_z(0)&\gets w_z(0)[w_x(1)w_y(0)+w_x(0)w_y(1)],\nonumber\\
 w_z(1)&\gets w_z(1)w_x(0)w_y(0).\label{eq:weights}
\end{align}
Because the deleted subtrees absorbed into distinct surviving variables are disjoint, induction identifies $w_v(0)$ and $w_v(1)$ with the number of extensions conditional on assigning $x_v=0$ or $1$. For any core witness $a$, multiplying $w_v(a_v)$ over all core variables and $w_v(0)+w_v(1)$ over isolated anchors gives its exact extension count $E(a)$; summing over all core witnesses matches the independent exact-cover count on all 1200 small inputs. Across the 1026 positive largest components under parity with lookahead, peeling reduces $M$ and $W$ in 601 cases and lowers $F$ in 484 (leaving 539 unchanged and raising 3). Across the 500 negative components, $W$ drops in 62, stays fixed in 389, and rises in 49 because recomputing lookahead scores can alter which region of a formula is explored first.

\subsection{A lower bound from each observed witness}\label{sec:certificate}
Our paired study uses 200 SAT-conditioned formulas at each of $n=600,1000,1200,1600$. Let B denote the original parity search with lookahead. Because propagation preserves every solution and leaves fix every active variable, the full tree of each component contains a distinct marked leaf for every satisfying assignment.

Restricting B's first witness to the surviving core variables of its largest component, let $E_B$ be the number of extensions within that component. Each extension reaches a distinct marked leaf, and a full binary tree with $\ell$ leaves has $2\ell-1$ vertices, so the largest component alone has complete tree size at least $2E_B-1$. Even dividing by the prefix $F_B$ summed over \emph{all} components therefore yields
\begin{equation}\label{eq:certificate}
 \frac{W_{B,1}}{F_B}\ge\frac{2E_B-1}{F_B}.
\end{equation}
Median $\log_2 E_B$ grows from 14.75 to 25.17, 29.58, and 40.75 across the four sizes. At $n=1600$, the base-two logarithm of the right-hand side of~(\ref{eq:certificate}) has minimum 12.78 and median 32.80, certifying a ratio above 7000 on every sampled formula from a single core assignment alone. As a stark larger-scale example, at $n=3200$ (instance 28 in the scaling archive) the first traversal visits only 180 nodes, yet a verified assignment on its largest component contains 72 disjoint pairs of degree-one variables with opposite values, immediately implying $W_{\rm largest}\ge 2^{73}-1$ by independent swaps (unlike this short-traversal example, the bound across all 200 formulas at $n=1600$ is free of post-selection).

\subsection{A paired comparison on satisfiable formulas}

On the 200 paired formulas per size (the $n=1600$ group overlaps the scaling archive), we compare four width-50, 1-first searches in randomized order within each formula: direct propagation (A), parity propagation (B), and their peeled counterparts (C and D). All 3200 runs finish below the $10^{12}$-node cap, every witness verifies against the original clauses, and all 1600 unpeeled counts match the archive; Table~\ref{tab:peel} reports medians alongside 10000-draw paired bootstrap intervals (Appendix~\ref{app:7}).

\begin{table}[!htbp]
\small
\centering
\caption{Peeling and parity on 200 formulas per size. Columns A--D give marginal medians of $F$. Ratios are medians of paired ratios. The last column counts increases under peeling with parity.}
\label{tab:peel}
\begin{tabular*}{.98\linewidth}{@{\extracolsep{\fill}}rrrrrrrrr@{}}
\toprule
$n$ & A & B & C & D & C/A & D/B (95\% interval) & D/C & $F_D>F_B$\\
\midrule
600  &38&37&20&19&0.545&0.531 [0.512, 0.556]&1.000&0\\
1000 &74&70&45&41&0.606&0.589 [0.573, 0.606]&0.939&4\\
1200 &97&89&57&54&0.634&0.618 [0.593, 0.638]&0.957&9\\
1600 &285&241&218&171&0.757&0.757 [0.720, 0.807]&0.936&23\\
\bottomrule
\end{tabular*}
\end{table}

\begin{figure}[!htbp]
\centering
\includegraphics[width=.96\linewidth]{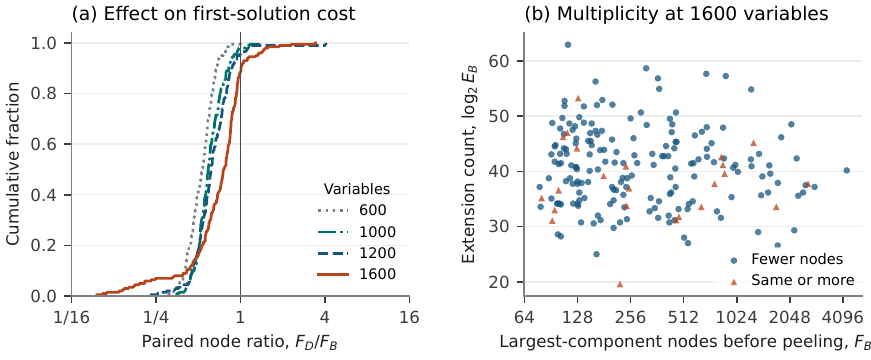}
\caption{Peeling under dynamic parity on 200 SAT-conditioned formulas per size. (a) Paired visit ratios $F_D/F_B$ below one indicate fewer visited nodes after peeling. (b) Each point counts the extensions of the core restriction of B's first witness on the largest component, colored by the direction of change in total node count.}
\label{fig:peeling}
\end{figure}

At $n=1600$, peeling removes a median of 69 clauses; with parity, the median paired ratio of visits is 0.757 and the 90th percentile drops from 1279 to 961, although 23 of the 200 searches visit more nodes (Figure~\ref{fig:peeling}). Appendix~\ref{app:8} examines these paired changes in relation to extension counts and instance selection.

\subsection{When the depth factor changes the verdict}

Let $r$ be the number of clauses deleted by peeling and $u$ the number of variables removed from the active columns. Because each deleted row contains a column private to that row at the time of deletion, removing the row lowers the $\mathbb{F}_2$ rank by one and dropping the resulting zero columns leaves the rank unchanged. Consequently,
\begin{equation}\label{eq:rank}
 d_B-d_D=u-r,\qquad
 \frac{P_{3/2,D}}{P_{3/2,B}}<1
 \quad\Longleftrightarrow\quad
 \frac{F_D}{F_B}<\left(\frac{d_B}{d_D}\right)^3
\end{equation}
for $d_D>0$, where $P_{p,j}=\sqrt{F_j}\,d_j^p$ is evaluated on the reduced search before lifting and $d_j$ is the initial nullity bound (distinct from the actual maximum depth visited before termination).

The rank identity holds across all 800 paired formulas. Although maximum visited depth falls on all 800 instances, the node count $F$ rises on 36, yet the depth-adjusted proxy $P_{3/2}$ drops on 796 (including 32 of the 36 instances with more nodes and 68 instances that require more trial assignments). At $n=1600$, the median ratio of depth-adjusted proxies is $0.621\ [0.596,0.642]$, even though D runs a median 17.9 times slower than C in concurrent C++ runs excluding preprocessing. Together, these discrepancies illustrate why an improvement in the depth-weighted proxy alone does not guarantee lower actual search work.

\section{Empirical scaling under two quantum backtracking cost models}\label{sec:results}

\subsection{What the quantum bounds permit}

Consider a component with complete tree size $W_i$ and depth at most $d_i$. For fixed error probability, Montanaro's detection bound scales as $O(\sqrt{U_i d_i})$ for a nonterminal tree given a bound $U_i\ge W_i$~\cite{mont}. A transcript of the first $F_i$ visits need not provide such a bound, as Proposition~\ref{prop:star} shows. Moreover, a benchmark restricted to satisfiable formulas requires a witness to be meaningful. A constant affirmative answer would pass a decision-only test on this sample.

Ambainis and Kokainis~\cite[Theorem 7]{ak} give a prefix detection bound with leading dependence $\sqrt{F_i}\,d_i^{3/2}$ up to logarithms. The algorithm also takes an upper bound on the full tree size, which enters logarithmically. If depth alone supplies the ceiling $2^{d_i+1}-1$, the logarithm of that ceiling is itself of order $d_i$. Dropping this factor can materially change a comparison as the input grows. Chakrabarti et al.~\cite[Theorems 1.2 and 1.5]{chak} discuss marked-node output and give an improved depth dependence under a branch-local heuristic model. Our depth exponent represents the Ambainis--Kokainis detection bound. It need not be optimal for finding a witness. To isolate the role of depth we evaluate two proxies.
\begin{equation}\label{eq:proxy}
 P_p=\sqrt F\,d^p,\qquad p\in\{0,3/2\}.
\end{equation}
We compute $P_p$ per instance before taking quantiles: $\Qz$ isolates the optimistic square-root term, while $\Qd$ retains the prefix depth penalty. For separate components, Cauchy--Schwarz gives $\sum_i\sqrt{F_i}\,d_i^{3/2}\le\sqrt F\,(\sum_i d_i^3)^{1/2}\le\Qd$, whereas $\sum_i\sqrt{F_i}\ge\Qz$.

\paragraph{Scope of the scaling comparison.}
Both proxies omit constant prefactors, logarithmic terms, error-management overhead, and coherent oracle synthesis, and the archive does not record per-vertex times needed for a variable-cost analysis~\cite{vihrovs}. Similarly, classical CDCL conflict counts and quantum tree queries live in incompatible operational units, so we compare dimensionless within-series growth rates across finite size windows rather than absolute runtimes. We report exploratory bootstrap intervals for individual comparisons and separate simultaneous bands for specified families of quantile comparisons.

\subsection{Instances and classical controls}

The 2600 SAT-conditioned searches at $n=1600,2000,2400,2800,3200$ have respective sample sizes 1000, 200, 1000, 200, and 200 (indices $0$ through $N_n-1$ at each size). At $n=3200$, all 43 initial four-hour timeouts were rerun to completion; Appendix~\ref{app:8} reports sample quantiles and C++/Python equivalence checks.

For classical baselines we run CaDiCaL 1.9.5~\cite{cadical} via PySAT~\cite{pysat} and Kissat 4.0.4~\cite{kissat} under two encodings (both including $a\lor b\lor c$, with either four ternary clauses excluding weights two and three or three pairwise binary exclusions), together with CryptoMiniSat 5~\cite{cms,soos} using native XOR clauses plus binary exclusions. Together these form five configurations across three solver families (we supply XOR clauses without inferring internal Gaussian-elimination frequency). Because CDCL solvers learn clauses from conflicts that reshape subsequent search~\cite{grasp}, we compare growth using the conflict-based cost $C_j$ equal to one plus the conflict count of configuration $j$. Five CryptoMiniSat runs at $n=3200$ hit a one-hour time limit and are ranked above all finite counts; Appendix~\ref{app:8} checks the opposite extreme, and excluding CryptoMiniSat leaves the minimum point slopes at the median and 90th percentile unchanged in both windows.

\subsection{Window slopes and uncertainty}\label{sec:stat}

Write $Q_q(X;n)$ for the $\lceil qN_n\rceil$-th smallest value of $X$ among $N_n$ instances at size $n$. For $a<b$ define the logarithmic quantile slope and the gap against the slowest-growing classical baseline by
\begin{align}
 s_q(X;a,b)&=\frac{1000}{b-a}\ln\!\left(\frac{Q_q(X;b)}{Q_q(X;a)}\right),\label{eq:slope}\\
 \gap(a,b)&=\min_{1\le j\le5}s_q(C_j;a,b)-s_q(P_p;a,b),\label{eq:gap}
\end{align}
both in units of $10^{-3}$ per variable, so positive $G$ indicates slower proxy growth than every classical configuration (regardless of which solver has the smallest absolute conflict count). We compare adjacent windows $[1600,2400]$ and $[2400,3200]$, their full span (Appendix~\ref{app:2}), and fits across all five sizes (Section~\ref{sec:fits}).

For the window comparisons we avoid parametric tail assumptions~\cite{tails} and run 20000 paired bootstrap replicates~\cite{efron} (with seeds and draw ordering recorded in Appendix~\ref{app:7}), sharing sampled instance indices across all costs and sharing the $n=2400$ resample across both windows. In each replicate we reselect the minimum classical slope and compute the window-to-window change, taking the 2.5th and 97.5th percentiles as pointwise intervals (at $n=3200$, the 90th percentile is observation 180 of 200).

\subsection{Growth at the median and in the upper tail}

\begin{figure}[!htbp]
\centering
\includegraphics[width=.88\linewidth]{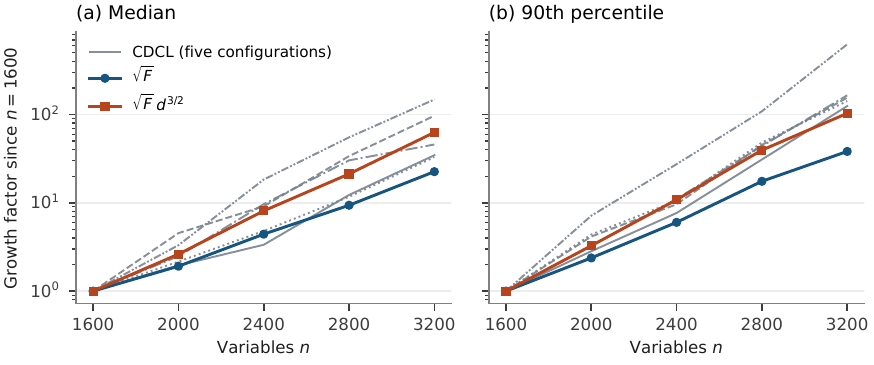}
\caption{Relative growth of cost quantiles normalized to $n=1600$ on a logarithmic scale. The five gray lines track the fixed CDCL configurations, blue circles show $\Qz=\sqrt{F}$, and orange squares show the depth-adjusted proxy $\Qd=\sqrt{F}\,d^{3/2}$. Sample sizes appear in Appendix~\ref{app:8}.}
\label{fig:growth}
\end{figure}

\begin{figure}[!htbp]
\centering
\includegraphics[width=.96\linewidth]{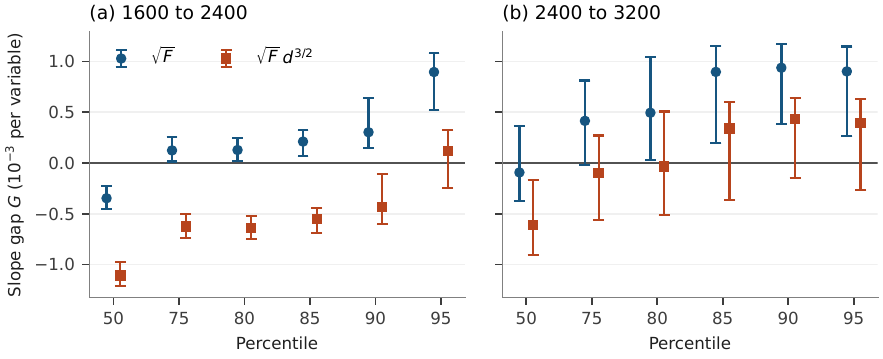}
\caption{Slope gap between the lowest classical conflict slope and each quantum prefix proxy across percentiles, with pointwise 95\% bootstrap intervals. Positive values favor the proxy; percentile levels are equally spaced for legibility.}
\label{fig:gaps}
\end{figure}

Figure~\ref{fig:growth} compares relative growth across all five sizes normalized to $n=1600$, and Figure~\ref{fig:gaps} and Table~\ref{tab:gaps} summarize the resulting slope gaps. From $n=2400$ to $3200$, the 90th percentile of $F$ grows 40.4-fold (from 37658 to 1521045), which the square root compresses to a factor of 6.36 for $\Qz$ and 9.52 for $\Qd$; by comparison, the slowest-growing classical baseline in the second window is ternary Kissat at 13.47 (after ternary CaDiCaL in the first window; Appendix~\ref{app:2} lists every individual slope). Because ternary Kissat is selected as the minimum in only 10417 of the 20000 bootstrap replicates in the second window, near-ties make the minimum-slope gap sensitive to comparator selection.

At the 90th percentile, the estimated scaling advantage for $\Qz$ is larger in the higher-size window, with the slope gap increasing from $0.304$ to $0.939$ in units of $10^{-3}$ per variable (Table~\ref{tab:gaps}); however, the pointwise interval for this increase includes zero (leaving its statistical significance unresolved), and at the 95th percentile the estimates remain nearly flat ($0.897$ and $0.903$, Figure~\ref{fig:gaps}).

\begin{table}[!htbp]
\small
\centering
\caption{Gap $G$ relative to the lowest CDCL slope and change between windows, in units of $10^{-3}$ per variable. Brackets give exploratory pointwise 95\% bootstrap intervals with the lowest classical slope reselected in each window and replicate. Estimates use unrounded slopes.}
\label{tab:gaps}
\begin{tabular*}{.99\linewidth}{@{\extracolsep{\fill}}lrrrr@{}}
\toprule
Proxy & $q$ & 1600--2400 & 2400--3200 & Later minus earlier\\
\midrule
$\Qz$ & .50 & $-0.346\ [-0.451,-0.228]$ & $-0.092\ [-0.371,0.369]$ & $0.254\ [-0.064,0.729]$\\
$\Qz$ & .90 & $0.304\ [0.149,0.640]$ & $0.939\ [0.381,1.172]$ & $0.634\ [-0.079,0.915]$\\
$\Qd$ & .50 & $-1.106\ [-1.206,-0.976]$ & $-0.611\ [-0.904,-0.162]$ & $0.495\ [0.149,0.956]$\\
$\Qd$ & .90 & $-0.433\ [-0.602,-0.104]$ & $0.434\ [-0.144,0.645]$ & $0.867\ [0.140,1.140]$\\
\bottomrule
\end{tabular*}
\end{table}

Retaining the depth factor reverses the early-window picture: at the 90th percentile, the $\Qd$ slope gap increases by $0.867$ with a positive pointwise interval (reflecting a $0.704$ rise in the lowest classical slope and a $0.163$ drop in the $\Qd$ slope), yet the later gap of $0.434$ still straddles zero. Across fixed classical solvers the corresponding change spans $-0.071$ (CryptoMiniSat) to $1.103$ (ternary CaDiCaL), with only the latter excluding zero, and at the median both adjusted gaps remain negative. Moreover, $\Qd/F=\sqrt{d^3/F}$ exceeds 5.48 on every one of the 2600 instances, illustrating how loose the asymptotic prefix upper bound remains at these sizes.

Marginal quantiles do not track a single set of hard formulas: with timeouts ranked last, only 9 to 11 of the 20 largest $F$ values at $n=3200$ fall among the top 20 conflict counts of any classical configuration. On a common high-conflict subset, both $\Qz$ window intervals straddle zero, and in an approximate simultaneous band across 13 quantiles, two windows, and the four non-timeout solvers, the smallest lower endpoints at $q=0.90$ are $-0.283$ and $-0.072$ (Appendix~\ref{app:8}).

\subsection{Five-size fits and simultaneous upper-tail bounds}\label{sec:fits}

Lu et al.~\cite{lu} estimated scaling on positive 1-in-3 SAT by fitting exponential growth to the reciprocal of the mean success probability of a quantum solver. Here we apply the same log-linear fitting approach to the distribution of instance costs: we first compute each prefix cost on each formula and then summarize the resulting distribution across instances. For a solver with instance success probability $p>0$, the analogous distinction is between $1/\mathbb{E}[p]$ and $\mathbb{E}[1/p]$, where the latter gives the expected number of independent attempts when a randomly chosen instance is held fixed until success; quantiles further distinguish typical costs from upper-tail behavior. Because our prefix summaries and CDCL conflict counts measure different quantities from success-probability reciprocals, the fitted bases carry different interpretations.

Let $S_n(X)$ denote a marginal sample quantile or the arithmetic mean of the instance costs $X$ at size $n$ (for instance, averaging $\sqrt F$ after taking the square root per formula), and fit each series separately by least squares with equal weight per size. Writing $J$ for the set of classical configurations ($|J|=5$ for quantiles and $|J|=4$ for the mean), we report the fitted base per variable and the gap in the slope units of~(\ref{eq:slope}),
\begin{equation}\label{eq:fit}
 \ln S_n(X)\simeq a_X+\beta_X n/1000,\qquad
 \widehat c_X=\exp(\widehat\beta_X/1000),\qquad
 \widehat G_p(S)=\min_{j\in J}\widehat\beta_{C_j}-\widehat\beta_{P_p}.
\end{equation}
Here a single classical configuration is selected across all five sizes; we resample formulas within each size in 10000 paired bootstrap replicates, refitting all series and reselecting the minimum in each replicate (Appendix~\ref{app:fits}).

\begin{table}[!htbp]
\centering\small
\caption{Five-size slopes and gaps in units of $10^{-3}$ per variable. Brackets give pointwise 95\% bootstrap intervals for the gaps. The CDCL column gives the minimum fitted slope among five configurations for the quantiles and four fully observed configurations for the mean. Gaps use unrounded estimates.}
\label{tab:fits}
\begin{tabular*}{.99\linewidth}{@{\extracolsep{\fill}}lrrrrr@{}}
\toprule
Summary & $\Qz$ & $\Qd$ & CDCL & $\widehat G_0$ & $\widehat G_{3/2}$\\
\midrule
Median & 1.955 & 2.593 & 2.170 & $0.215\ [0.055,0.335]$ & $-0.422\ [-0.583,-0.304]$\\
90th percentile & 2.321 & 2.942 & 3.011 & $0.690\ [0.514,0.865]$ & $0.069\ [-0.116,0.231]$\\
Mean & 2.122 & 2.760 & 2.875 & $0.753\ [0.599,0.841]$ & $0.115\ [-0.039,0.203]$\\
\bottomrule
\end{tabular*}
\end{table}

At the 90th percentile, the fitted base for $\Qz$ is $1.002324$, below the smallest CDCL base of $1.003016$ (ternary CaDiCaL), corresponding to a slope gap of $0.690\ [0.514,0.865]$. Over the fitted span from $1600$ to $3200$ variables, this corresponds to a fitted growth factor of about $41$ for $\Qz$ versus $124$ for the slowest-growing CDCL conflict series, each relative to its own fitted value at $n=1600$ (because the two series use different units, their growth factors cannot be interpreted as a runtime speedup). Restricting the fit to the largest four sizes gives a gap of $0.639\ [0.289,0.924]$, and omitting any single size yields point gaps from $0.443$ to $0.740$ with every pointwise lower limit positive; these overlapping fits reuse the same archive to test sensitivity to size selection.

The arithmetic mean also favors $\Qz$ in the full fit (Table~\ref{tab:fits}) and in both windows, reflecting aggregate effort with heavy weight on the largest observations. By contrast, the median favors $\Qz$ in the full fit but loses that advantage in both windows, where different classical configurations attain the minimum (Appendix~\ref{app:2}). We highlight the 90th percentile because it captures upper-tail growth, admits all five comparators under the stated timeout convention, and retains a positive pointwise gap in both windows.

\begin{figure}[!htbp]
\centering
\includegraphics[width=.92\linewidth]{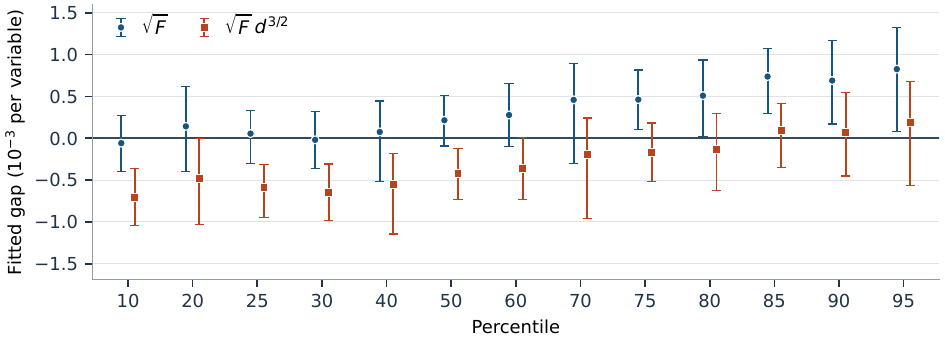}
\caption{Five-size slope gaps against the four fully observed CDCL configurations. Each marker gives the smallest fitted difference, and the bars take the minima over the four configurations of the lower and upper limits, respectively, from a single approximate 95\% simultaneous band over 13 quantiles, two proxies, and four configurations. Percentile levels are equally spaced for legibility.}
\label{fig:fits}
\end{figure}

The upper-tail signal extends beyond a single percentile: in Figure~\ref{fig:fits}, the simultaneous lower limits for $\Qz$ are positive at all five tested levels from the 75th through the 95th percentile (including $0.171$ at the 90th), whereas the median lower limit is $-0.093$ and no tested percentile yields a positive lower limit for $\Qd$. This band applies specifically to the common five-size fit, while the window-level bands and the shared high-conflict subset comparison address separate questions.

\subsection{Sensitivity to omitted costs}

To test sensitivity to unmodeled polynomial overhead, we multiply the proxy by $n^r$ over a window $[a,b]$. Because this factor is constant at each size, the shifted gap and break-even exponent are exact:
\begin{equation}\label{eq:rstar}
 G_{q,p}^{(r)}(a,b)=G_{q,p}(a,b)-1000r\frac{\ln(b/a)}{b-a},
 \qquad
 r_*=\frac{(b-a)G_{q,p}(a,b)}{1000\ln(b/a)} .
\end{equation}
A positive gap persists only for $r<r_*$. For $\Qd$ at the 90th percentile, the second window gives $r_*=1.21$ (so even a linear factor $r=1$ shrinks the point gap from $0.434$ to $0.074$), while over the full span $[1600,3200]$ the adjusted gap is only $0.118\ [-0.091,0.267]$ with $r_*=0.27$. Extrapolating from the last window alone is therefore highly sensitive to oracle assumptions.

This sensitivity matters concretely for the parity-lookahead search, where each node may probe both values of up to 50 candidates and restart after forced assignments. Without QRAM, a clean reversible circuit for a single unit insertion into a reduced parity matrix uses $5k(k+1)+1$ Toffoli gates for $k$ active variables plus Clifford gates (Appendix~\ref{app:6}, which also bounds a full node via Bennett's simulation~\cite{bennett}). Even a quadratic \emph{relative} overhead would exceed both break-even exponents above, though the true relative exponent also depends on how classical work per conflict scales with $n$. By contrast, the direct-propagation control in Appendix~\ref{app:3} preserves the favorable upper-tail pattern for $\Qz$ without parity elimination.

\paragraph{Exponential rates and finite-size slopes.}
A polynomial depth cost behaves differently in the asymptotic limit. For any satisfiable positive 1-in-3 formula with at least one clause, the all-ones assignment satisfies the parity equations yet violates exact-one, so it differs from every witness on the active variables. The parity space therefore contains at least two points, giving $1\le d\le n_{\rm eff}\le n$ and hence $\Qz\le\Qd\le n^{3/2}\Qz$ instance by instance. Because arithmetic means and fixed quantiles preserve pointwise order and commute with multiplication by a positive constant, either summary (empirical or population) satisfies
\begin{equation}\label{eq:rate}
 0\le \frac{\ln S_n(\Qd)-\ln S_n(\Qz)}{n}
 \le \frac{3\ln n}{2n}\longrightarrow 0.
\end{equation}
This bound allows the two proxies to rank formulas differently, yet forces the two sequences of normalized log summaries to share the same $\liminf$ and $\limsup$. If the rates $\alpha_X=\lim_{n\to\infty}n^{-1}\ln S_n(X)$ exist and are finite for $\Qz$ and a fixed finite set of classical configurations, then for either proxy
\[
 \min_{j\in J}\frac{S_n(C_j)}{S_n(P_p)}
 =\exp\{n\delta+o(n)\},\qquad
 \delta=\min_{j\in J}\alpha_{C_j}-\alpha_{\Qz}.
\]
A strictly positive $\delta$ would survive additional factors bounded above and below by fixed powers of $n$. However, Equation~(\ref{eq:rate}) establishes neither the existence of these rates nor the sign of $\delta$; indeed, allowing each fitted series its own polynomial prefactor leaves the 90th-percentile exponential gap for $\Qz$ poorly determined across these five sizes (Appendix~\ref{app:fits}).

\section{Discussion and conclusions}\label{sec:discussion}

\paragraph{Empirical scaling evidence and its scope.}
The clearest evidence of a scaling advantage under the idealized square-root model $\Qz=\sqrt{F}$ comes from the upper tail. At the 90th percentile, $\Qz$ grows more slowly than all five CDCL conflict baselines in both size windows with positive pointwise lower confidence limits, and in the five-size fit an approximate 95\% simultaneous band supports the same ordering across all five tested percentiles from the 75th through the 95th against the four fully observed configurations. Although the estimated 90th-percentile slope gap is larger in the higher-size window ($0.304$ to $0.939$), the interval for the increase includes zero, leaving widening unresolved.

The scope of this evidence depends strongly on both the cost model and the instance population being compared. Including the $d^{3/2}$ depth factor makes the five-size gap inconclusive at the 90th percentile (and reverses the early-window sign), and restricting the comparison to a shared high-conflict subset likewise yields inconclusive window estimates. Furthermore, translating ideal detection into a practical speedup faces two structural information bottlenecks: the inputs required by detector bounds are themselves costly (on marked trees the conditional mean depends on mark geometry, on negative instances exact sizes came from full enumeration, and parity-dimension ceilings remained loose by more than $170$ bits), and on satisfiable formulas a single witness can certify exponentially many unvisited leaves, severing the first-solution prefix $F$ from the complete tree size $W$. Thus, even when the shared asymptotic exponential rate of $\Qz$ and $\Qd$ exists, it does not guarantee a witness-finding speedup.

\paragraph{What tree statistics can and cannot certify.}
For detection on a specified tree, a classical tree statistic certifies a quantum precision decision whenever its approximation error stays within the margin to the risk threshold at the relevant grid lengths. On unmarked full binary trees, size and root weight fix the conditional mean $\mu$ and bound the variance $V$ via the comb extremum, which sufficed to certify all 149 held-out nonterminal negative components (with four local refinements). Conversely, in the five-density sample a single repeated 11-vertex comb produced three mean-approximation misses, and in every case the variance certificate properly flagged the test as inconclusive.

Theorem~\ref{thm:finite} and Corollary~\ref{cor:risk} establish the fundamental boundary behind these observations: no finite list of inverse spectral moments determines the minimum phase-bit count across unmarked full binary trees. Even for any preassigned false-positive target $\varepsilon\in(0,1)$, equal-size, equal-depth tree pairs matching arbitrarily many moments can require phase-bit counts differing by one at a suitably chosen common root weight. The 23-vertex pair in Figure~\ref{fig:boundary} shows that two matching moments already permit a visible crossing with an integer weight satisfying $h\ge D$.

\paragraph{Limitations and open questions.}
Several natural problems remain open. For the uniform variance bound of Theorem~\ref{thm:uniform}, the seven-vertex marked counterexample shows that the constant one fails at $\mu=409/328$, leaving open the exact smallest valid mean cutoff below four. For finite-moment indistinguishability, the probability gap in Theorem~\ref{thm:finite} decays exponentially in the moment order and Corollary~\ref{cor:risk} tunes $h$ per pair without enforcing $h\ge D$; it remains open whether arbitrarily high-order decision crossings persist at a single preassigned weight or on trees produced directly by SAT backtracking. Finally, resolving whether quantum backtracking achieves a genuine runtime speedup on positive 1-in-3 SAT will require a concrete witness-finding algorithm, explicit coherent tree-access and fault-tolerant resource estimates, and classical baselines evaluated under an identical output and error specification. Taken together, our results identify a regime in which an idealized quantum backtracking model exhibits favorable empirical scaling while providing rigorous mathematical tools to determine how reliably classical tree statistics can certify quantum-walk precision.

\section*{Reproducibility}
Appendices~\ref{app:1}--\ref{app:8} detail the derivations, sampling seeds, numerical checks, and statistical protocols. They include the four local certificates (Appendix~\ref{app:1}), the Green-matrix derivation of the moment formulas (Appendix~\ref{app:4}), and independent checks of the spectrum, phase register, and finite-moment constructions (Appendix~\ref{app:7}). We fixed the unmarked mean predictor before drawing the held-out negative sample. We developed the marked-tree analysis, calibration certificates, and partial-search ceilings retrospectively. All scaling analyses, including the choice of summaries, are exploratory and reuse the same archive.

\section*{Code and data availability}
We will make the simulation code, analysis scripts, and datasets supporting this study publicly available when we submit the manuscript to a peer-reviewed journal. Until then, these materials are available from the corresponding author upon reasonable request.

\section*{Acknowledgements}
This study was financed in part by the S\~ao Paulo Research Foundation (FAPESP), Brazil (Process Nos. 2025/25586-5 and 2021/02120-0). Generative AI tools (OpenAI ChatGPT, Anthropic Claude and Google Gemini) were used to assist with software development, and ChatGPT for language editing; the authors reviewed and verified all AI-assisted output and are responsible for the manuscript and the software.

\FloatBarrier
\clearpage
\appendix
\renewcommand{\thesection}{\Alph{section}}
\numberwithin{figure}{section}
\numberwithin{table}{section}
\numberwithin{equation}{section}
\pdfbookmark[0]{Appendices}{appendices}
\FloatBarrier
\section{Arithmetic certificates for the boundary tests}\label{app:1}
The detector uses an unmarked full binary tree with $W=2K+1$, root weight $h$, $T=1+h(W-1)$ and $B_K=hK(K-1)(4K+1)/3$. For the 149 nonterminal holdout trees, allowance $B_K/T^2$ certifies 145 minima; Table~\ref{tab:local} lists the remaining four comparisons.

\begin{table}[!htbp]
\small
\centering\small
\caption{The critical length $L$ is the member of the adjacent pair that needs a tighter bound. Margin is the distance from the prediction to the nearer endpoint of the threshold bracket. The last column gives the decision on the 5\% false-positive target at that length. Values are rounded.}
\label{tab:local}
\begin{tabular*}{\linewidth}{@{\extracolsep{\fill}}rrrrrrrrr@{}}
\toprule
$n$&Index&$W$&$h$&$T$&$L$&Margin&$B_K/(4T^2)$&Result at $L$\\
\midrule

900&30008&27&747&19423&256&0.0020964&0.0013643&fail\\
900&30032&27&749&19475&256&0.0032035&0.0013606&fail\\

900&30113&27&746&19397&256&0.0015419&0.0013661&fail\\
1100&30060&83&924&75769&512&0.0082599&0.0036294&pass\\
\bottomrule
\end{tabular*}
\end{table}

\textbf{Threshold.} Put $b(p)=\sum_{j=24}^{64}\binom{64}{j}p^j(1-p)^{64-j}$. This is strictly increasing for $0<p<1$. Substitution of the rationals $p_-=0.27377933501447$ and $p_+=0.27377933501448$ gives $b(p_-)<1/20<b(p_+)$. An upper bound $p_L\le p_-$ certifies a pass. A lower bound $p_L\ge p_+$ certifies a failure. Rounding the sufficient envelope $T/L^2$ uses the same bracket.

\textbf{Polynomial.} Put $S_1(u)=u$, $S_{2j}(u)=4S_j(u)(1-S_j(u))$. Thus $S_j(u)=\sin^2(j\arcsin\sqrt u)$ at dyadic $j$. Set $t=1/y=T/x$. Write
\[
 P(t)=t^2 f_L(T/t)=\frac{Tt}{L^2}S_L(t/T),\quad
 \alpha_0=P(1),\quad c=P'(1)-P(1),\qquad \Lambda(y)=c+(\alpha_0-c)y.
\]
Then $\Lambda(y)$ is the tangent to $f_L(Ty)$ at $y=1$ from Theorem~\ref{thm:uniform}. The numerator of
\[
 Q(t)=\frac{P(t)-ct^2-(\alpha_0-c)t}{(1-t)^2}
\]
has a double zero at 1, so $Q$ is a polynomial. On $y\ge1/4$ it suffices to show $1\pm4Q(t)\ge0$ for $0\le t\le4$. Multiply through by $L^2T^{L-1}$ to work over the integers. For each sign let the resulting coefficients be $b_i$, $0\le i\le m=L-1$. Substitute $t=4z/(1+z)$ and multiply by $(1+z)^m$. The coefficient of $z^k$ is
\[
 \sum_{i=0}^k b_i\,4^i\binom{m-i}{k-i}.
\]
All coefficients are strictly positive for both signs in each of the four rows, proving the inequalities for $z\ge0$ and at the endpoint by continuity.

\textbf{Remaining interval.} For $1/T\le y\le1/4$ use $0\le f_L(Ty)\le Ty/L^2$. At both $y=0$ and $1/4$, each of $\Lambda(y)$ and $Ty/L^2-\Lambda(y)$ is bounded above by $15/64-3y/8$, the tangent to $(1-y)^2/4$ at $1/4$. Linearity and convexity give the required inequality throughout, and taking expectations cancels the slope.

\textbf{Independent calculation.} As an independent check, obtaining $S_L$ directly from the closed-form coefficients of $[1-\mathsf T_L(1-2u)]/2$ with $\mathsf T_L$ the first-kind Chebyshev polynomial,
\[ [u^k]S_L(u)=(-1)^{k+1}\frac{L}{L+k}\binom{L+k}{2k}2^{2k-1}\qquad(1\le k\le L), \]
which also follows from $u(1-u)S_L''+(1/2-u)S_L'+L^2S_L=L^2/2$ with $S_L(0)=0$, dividing out the double zero in the monomial basis, and running all sign and endpoint tests over integers and rationals confirms all $2(3\cdot256+512)=2560$ positive coefficients across the four rows. We independently verified the positivity of all 2560 coefficients using the homogeneous doubling recurrence.

\textbf{Uniform size limits.} For all 144 distinct pairs $(U_{\max},h)$ we check every odd $3\le W<U_{\max}$ at the selected $L$. In 2788 cases $T/L^2$ suffices. Both remaining tests have $U_{\max}=83$, $h=924$ and $L=512$. They have $(W,T)=(79,72073)$ and $(81,73921)$. In both cases $f_L(T)+B_K/T^2<p_-$. Thus no local test at a smaller size is needed.

\FloatBarrier
\section{Scaling data and individual comparators}\label{app:2}
$F$ is the summed first-solution count and $d$ is the summed initial nullity, with $\Qz=\sqrt F$ and $\Qd=\sqrt F\,d^{3/2}$ evaluated per instance before taking quantiles. Table~\ref{tab:rates} lists the individual logarithmic growth rates corresponding to Figure~\ref{fig:growth} in the main text.

\begin{table}[!htbp]
\small
\centering\small
\caption{Logarithmic growth rates in units of $10^{-3}$ per variable. T and P denote ternary and pairwise encodings. Bold entries indicate the lowest classical slope in each row.}
\label{tab:rates}
\begin{tabular*}{.98\linewidth}{@{\extracolsep{\fill}}lrrrrrrrr@{}}
\toprule
Window & $q$ & $\Qz$ & $\Qd$ & CaDiCaL T & CaDiCaL P & Kissat T & Kissat P & CryptoMiniSat\\
\midrule
1600--2400 & .50&1.857&2.617&\textbf{1.511}&2.764&1.962&2.834&3.637\\
2400--3200 & .50&2.038&2.557&2.919&2.953&2.407&\textbf{1.946}&2.610\\
1600--2400 & .90&2.242&2.980&\textbf{2.546}&2.831&2.946&3.003&4.140\\
2400--3200 & .90&2.312&2.816&3.486&3.476&\textbf{3.250}&3.380&3.906\\
\bottomrule
\end{tabular*}
\end{table}

Table~\ref{tab:rates} shows why the choice of quantile affects the comparison. Between 1600 and 3200 variables the ratio of the 90th percentile to the median changes from 2.08 to 3.53 for $\Qz$, from 2.01 to 7.25 for ternary CaDiCaL, and from 2.23 to 9.62 for ternary Kissat. Part of the compression is mathematical. The corresponding ratio for $F$ itself rises from 4.34 to 12.47. Attributing the narrower spread of $\Qz$ entirely to the branching rule would therefore be misleading.

\subsection{Changing the classical comparator}

The configuration with the smallest slope can change at the common endpoint. For equal windows, write $s_{j1}$ and $s_{j2}$ for the two classical slopes at a given quantile. The increase in the full-span gap relative to the mean of the two window gaps is
\begin{equation}\label{eq:switch}
 \min_j\frac{s_{j1}+s_{j2}}{2}
 -\frac{\min_j s_{j1}+\min_j s_{j2}}{2}\ \geq\ 0.
\end{equation}
Indeed, every fixed configuration has a slope at least as high as the window minimum in each window. The proxy slopes telescope. Consequently, a proxy can lose in both windows but win over their union. At the median, $\Qz$ has gaps $-0.346$ and $-0.092$ in the separate windows, yet its full-span gap against the best fixed configuration is $+0.237$. The apparent reversal follows from the choice of comparator. At the 90th percentile the corresponding full-span gap is $+0.739$.

\subsection{Five-size fits and sensitivity checks}\label{app:fits}

\paragraph{Local and global slopes.}
For sizes $n_i=1600+400i$, $0\le i\le4$, let $y_i=\ln S_{n_i}(X)$ and $s_i=(y_i-y_{i-1})/0.4$ for $i\ge1$. Centering $n_i/1000$ in the least-squares formula gives
\[
 \widehat\beta_X=\frac{-2y_0-y_1+y_3+2y_4}{4}
 =\frac{2s_1+3s_2+3s_3+2s_4}{10}.
\]
The center has zero slope weight, so dropping $n=2400$ leaves the slope unchanged. With only the largest three sizes the slope equals the endpoint slope on $[2400,3200]$. For $\Qz$ this three-size fit gives $0.939\ [0.390,1.175]$ at the 90th percentile and $-0.092\ [-0.363,0.367]$ at the median. The intervals differ slightly from Table~\ref{tab:gaps} because they use different resamples.

The same minimum inequality as in~(\ref{eq:switch}) applies with these positive weights. Allowing the classical configuration to change on each 400-variable interval gives weighted $\Qz$ gaps of $-0.342$ at the median and $0.405$ at the 90th percentile, compared with $0.215$ and $0.690$ for one configuration over the five sizes; the four local 90th-percentile gaps are $0.437,-0.217,0.769,0.760$, confirming that even this upper-tail comparison can reverse on a short interval.

\paragraph{Means and timeouts.}
For the four complete configurations, the mean-based $\Qz$ gaps on the two 800-variable windows are $0.436\ [0.340,0.531]$ and $0.869\ [0.501,1.114]$ using the resamples below. At $n=3200$, the largest 20 of 200 values in each series contribute $35.9\%$ of the sum for $\Qz$ and $53.6$--$67.6\%$ for the four conflict costs, so the mean gives substantial weight to magnitudes above the 90th percentile. CryptoMiniSat's mean is unknown; assigning cost one to each timeout minimizes its fitted slope because only the largest size is affected and its slope weight is positive. The resulting five-size slopes of $3.772$ for the mean and $3.766$ for the 90th percentile both exceed the corresponding CDCL minima in Table~\ref{tab:fits}.

\paragraph{Resampling.}
For Table~\ref{tab:fits}, Figure~\ref{fig:fits}, and the sensitivity checks here, we used NumPy PCG64 with seed 20261223. In ascending size order, we drew a $10000\times N_n$ array of 64-bit indices uniformly with replacement from $0,\ldots,N_n-1$ in row-major order, so each row selects the same formulas for every series, summary, and fit at that size. Pointwise 95\% intervals use the linearly interpolated 2.5th and 97.5th bootstrap percentiles and reflect sampling variability at fixed sizes, conditional on the chosen analysis.

For the simultaneous band, let $k=(q,p,j)$ index the 13 quantiles listed in Appendix~\ref{app:8}, the two proxies, and the four fully observed configurations. Let $\widehat\Delta_k=\widehat\beta_{C_j}-\widehat\beta_{P_p}$ at quantile $q$ and $\sigma_k$ be the sample standard deviation of its bootstrap estimates $\widehat\Delta^*_{bk}$. The empirical 95th percentile of
\[
 M_b=\max_k |\,\widehat\Delta^*_{bk}-\widehat\Delta_k\,|/\sigma_k
\]
is $u=3.99947$. For each $(q,p)$, we take the minimum over $j$ of $\widehat\Delta_k-u\sigma_k$ and separately of $\widehat\Delta_k+u\sigma_k$; whenever all 104 contrasts lie within their bands, the minima lie within these limits. This approximate band excludes the means, other fitting ranges, other models, and the window comparisons.

\paragraph{Sensitivity to the functional form.}
At the 90th percentile, the five-size log-linear fits achieve $R^2=0.9981$ for $\Qz$ and $0.9933$ for ternary CaDiCaL, yet a close fit over these sizes still leaves considerable uncertainty about extrapolation. Adding $\gamma_X\ln(n/1000)$ to each regression in~(\ref{eq:fit}) allows separate polynomial prefactors, but the regressors $n$ and $\ln n$ have correlation $0.9948$ and only two residual degrees of freedom remain per series. For $\Qz$, the 90th-percentile gap between the fitted exponential coefficients becomes $0.350\ [-2.057,1.397]$ with timeouts ranked last, $-0.718\ [-2.938,0.882]$ with cost one, and $0.350\ [-1.533,1.814]$ using only the four complete configurations. The fitted exponential coefficients alone are therefore a poor guide to the limiting rate difference.

\FloatBarrier
\section{Controls for preprocessing and omitted costs}\label{app:3}

\subsection{What parity elimination contributes}\label{sec:ablate}

We use the first 200 indices at both 2400 and 3200 for a paired comparison with a search that uses the same lookahead and value order. The control propagates the original clauses directly. One true variable forces the other two to zero, and two zeros force the remaining variable to one. Denote its count by $F_{\rm dir}$. Three control runs at 3200 reached the $10^7$-node cap. For these we bound $F/F_{\rm dir}$ between zero and the ratio obtained at the recorded lower bound on $F_{\rm dir}$. Both endpoints yield identical control 90th percentiles for the original samples.

\begin{table}[!htbp]
\small
\centering\small
\caption{Parity ablation on matched subsets of 200 instances per size. Each column uses empirical order statistics. The interval on the last row reflects censoring.}
\label{tab:control}
\begin{tabular*}{.95\linewidth}{@{\extracolsep{\fill}}rrrrrr@{}}
\toprule
$n$ & Median $F$ & Median $F_{\rm dir}$ & $Q_{.90}(F)$ & $Q_{.90}(F_{\rm dir})$ & Median $F/F_{\rm dir}$\\
\midrule
2400&4151&4399&30484&34414&0.912\\
3200&121942&151774&1521045&2212547&$[0.907,0.908]$\\
\bottomrule
\end{tabular*}
\end{table}

The distinction between a typical paired saving and a change in a population quantile is visible in Table~\ref{tab:control}. At 3200, the ratio of the two medians is 0.803, whereas computing a ratio on each instance before taking the median gives about 0.91. The 90th-percentile slope difference $s_{.90}(F)-s_{.90}(F_{\rm dir})$ is $-0.317$ with a paired interval of $[-0.708,0.309]$ (10000 resamples; Table~\ref{tab:seeds}), with the same rounded endpoints at either censoring extreme. Against the minimum CDCL slope on this matched subset, the square-root gaps are 1.009 with elimination and 0.850 without, so the favorable upper-tail pattern persists even without the parity system.

The additional per-node work is substantial: at $n=2400$ and $3200$, the median paired elapsed-time ratios of the two C++ implementations are about 25 and 33 (with parity elimination slower), motivating explicit circuit costing.

\subsection{Operation counts and cost sensitivity}
At a node with 50 candidates, one pass can require 100 trial propagations and each forced value restarts the pass. For a component of $u$ variables with $m_i$ clauses, a simple dense bit implementation updates a reduced system in $O(u^2)$ bit operations per equation, and a propagation chain processes at most $u$ assignments while scanning $O(m_i)$ occurrences, giving a loose $O((u+m_i)u^2)$ bound per trial across at most $u+1$ passes. A coherent oracle must additionally support reversible access and uncomputation.

\subsection{Paired deletion of two singletons}
Each row of Table~\ref{tab:signs} uses the same 200 inputs for the original parity search B and the peeled parity search D, comparing integer products $F_Dd_D^3$ and $F_Bd_B^3$ with initial parity nullities to avoid roundoff. Maximum depth reached before stopping falls on all 800 inputs (only the $n=1600$ subset overlaps the main scaling experiment).

\begin{table}[ht]
\centering\small
\caption{Direction of the change under peeling. The last two columns are subsets of the fourth column and need not be disjoint.}\label{tab:signs}
\begin{tabular*}{\linewidth}{@{\extracolsep{\fill}}rrrrrr@{}}
\toprule
$n$&Median proxy ratio&More nodes&Lower proxy&Also more nodes&Also more probes\\
\midrule
600&0.521&0&200&0&4\\
1000&0.551&4&200&4&18\\
1200&0.571&9&198&7&12\\
1600&0.621&23&198&21&34\\
\bottomrule
\end{tabular*}
\end{table}

\FloatBarrier
\section{Conditional moments and the sharp filter bound}\label{app:4}
\subsection{Dirichlet Green matrix}

Use the augmented network of Theorem~\ref{prop:moment}. The root is live, and the marks and the extra vertex $\sigma$ form the absorbing boundary. In the notation of the main text, put $\mathcal L=\Delta(I-P)$ on the live vertices and let $e_r$ denote the root coordinate in either the live space or its even block. A unit current injected at the root gives
$\mathcal L^{-1}e_r=a u$. The even block of $\mathcal L^{-1}$ is $\Delta_e^{-1/2}(I-Q)^{-1}\Delta_e^{-1/2}$ by the Schur complement. The spectral measure calculation of Theorem~\ref{prop:moment} implies that the unnormalized nonzero-phase moments are
\[
 M_j=\rho\,\mathbb E X^j
 =\eta\left[(I-Q)^{-(j+1)}\right]_{rr},\qquad j=0,1,2,\ldots .
\]
In particular $M_0=\gamma a$. We now avoid the first-passage recurrence and compute $M_1$ and $M_2$ directly. Since
$(I-Q)^{-1}e_r=a\sqrt{\delta_r}\,\Delta_e^{1/2}u_e$,
putting $b_i=\delta_i u_i$ on even live vertices and zero elsewhere gives
\[
 \mu=M_1/\rho=a\sum_{i\ {\rm even,\ live}}\delta_i u_i^2,\qquad
 M_2/\rho=a b^{\mathsf T}\mathcal L^{-1}b,\qquad
 V=a b^{\mathsf T}(\mathcal L^{-1}-a uu^{\mathsf T})b .
\]
Write $J_\pm$ for the diagonal matrix of parity signs. The adjacency terms cancel in $u^{\mathsf T}J_\pm\mathcal L u=1/a$. The difference between even and odd sums is therefore $1/a$, so
\[
 2\mu-1=a\sum_{i\ {\rm live}}\delta_i u_i^2.
\]
This is the escape-time quantity of Apers and Piddock (Lemma 4 of \href{https://arxiv.org/abs/2211.16379}{arXiv:2211.16379}) with voltage $a u$ and effective resistance $a$. It is also the conditional mean exit time through $\sigma$. Conditioning on that edge selects the final departure from the root directly to the boundary. The return history before that departure has the same law as before the last departure to any absorbing boundary.

Let $I$ be the live vertices other than the root. Block inversion makes the root row and column of $\mathcal L^{-1}-a uu^{\mathsf T}$ zero and its interior block $(\mathcal L_{II})^{-1}$. For $D_u=\mathrm{diag}(u_I)$ the matrix $D_u\mathcal L_{II}D_u$ is the Laplacian of the live tree with conductances $c_v$ and the root grounded. Harmonicity gives the diagonal. With injections $D_u b_I$, conservation forces current
\[
 Z_v=\sum_{\substack{i\ {\rm even,\ live}\\ i\ {\rm in\ subtree}\ v}}\delta_i u_i^2
\]
through edge $v\to\pi(v)$. The energy is the sum of squared currents divided by conductance. Consequently
\[
 \mu=aZ_r,\qquad V=a\sum_{v\ne r\ {\rm live}}\frac{Z_v^2}{c_v}.
\]
For an empty interior the sum is zero. Every live edge below $v$ has exactly one even endpoint. Its conductance enters $Z_v$ once. The incoming edge enters precisely when $v$ is even. Hence $Z_v=S_v+\mathbf 1_{\{v\ {\rm even}\}}c_v$, also at the root. Expanding $Z_v^2/c_v$ gives the variance of Theorem~\ref{prop:moment} because
\[
 \sum_{v\ne r\ {\rm even,\ live}}(2S_v+c_v)=\sum_{v\ne r\ {\rm live}}S_v .
\]
Indeed a live edge entering depth $j\ge1$ has multiplicity $2\lfloor(j-1)/2\rfloor+\mathbf 1_{\{j\ {\rm even}\}}=j-1$ on the left and $j-1$ on the right. In particular $V=0$ exactly when the live tree has depth at most one. This includes a star with marked and unmarked leaves.

The unweighted case shows the connection to the classical variance formula directly. Without marks and with $h=1$, the augmented network is an ordinary unit tree. Formula~(5.85) in Aldous and Fill~\cite[Sec.~5.3, Eq.~(5.85)]{aldous}, applied to the edge from $r$ to $\sigma$, gives for the exit time $\tau$
\[
 \mathrm{Var}(\tau)=-(2W-1)+(2W-1)^2+2\sum_{v\ne r}(2s_v-1)^2 .
\]
Indeed the degree sum on the root side is $2W-1$ and that below edge $v$ is $2s_v-1$. Since $\tau=2N+1$, subtracting $4(W^2-W)$ and dividing by eight recovers $\sum_{v\ne r}s_v(s_v-1)$. The spectral interpretation uses the geometric mixture in Theorem~\ref{prop:moment}.

To evaluate the formula, compute the conductance $g_v$ to descendant marks from the children. Each marked child contributes one and each live child contributes $g_j/(1+g_j)$. Then $a=1/(\gamma+g_r)$ and $u_j=u_v/(1+g_j)$ for a live child $j$. A final upward pass gives $S_v$. These passes count arithmetic operations. Exact rational bit lengths can grow with the tree.

\subsection{A uniform tangent bound for the phase filter}
\begin{lemma}\label{lem:tangent}
For every integer $L\ge1$, every $\mu\ge4$ and $y\ge1/\mu$, the tangent
$\Lambda(y)=f_L(\mu)+\mu f_L'(\mu)(y-1)$ satisfies
\[
 |f_L(\mu y)-\Lambda(y)|\le(1-y)^2.
\]
\end{lemma}
\begin{proof}
The case $L=1$ is immediate since $f_1=1$. For $L=2$ the absolute remainder is $(1-y)^2/(\mu y)$ by $f_2(x)=1-1/x$, so the claim holds even for $\mu\ge1$.

For $\phi=\arcsin(x^{-1/2})$ at $x>1$ direct differentiation yields
\[
 f_L''(x)=\frac{\cos(2L\phi)}{2x(x-1)}
 +\frac{(2-x)\sin(2L\phi)}{4Lx(x-1)^{3/2}},\qquad
 |f_L''(x)|\le\frac{x+|2-x|}{2x^2(x-1)} .
\]
The last step uses $|\sin(2L\phi)|\le L\sin(2\phi)$. For $x\ge2$ this gives $1/x^2$. Put $f=f_L$ and consider $L\ge3$ from now on. For the rest of this proof write $\phi=\arcsin(\mu^{-1/2})\le\pi/6$, $z=L\phi$, $t=L\sin\phi$, $y=x/\mu$. Direct differentiation gives
\[
 \Lambda(y)=y f(\mu)+(1-y)c,\qquad c=f(\mu)-\mu f'(\mu)=\frac{\sin z\cos z}{t\cos\phi} .
\]
For $y\ge1/2$, Taylor's integral remainder on arguments at least $\mu/2\ge2$ gives
\[ |f(\mu y)-\Lambda(y)|\le (1-y)^2\int_0^1\frac{1-v}{(1-v/2)^2}\,dv=4(\log 2-1/2)(1-y)^2 . \]
The coefficient is below one. We treat $1/\mu\le y<1/2$ in four cases. In all of them $t\ge3z/\pi$ by concavity of sine on $[0,\pi/6]$.

\textbf{Case 1.}
If $x\ge b_*=\csc^2(\pi/L)$, use the polynomial factorization
\[
 f(v)=\prod_{k=1}^{L-1}(1-b_k/v),\qquad b_k=\csc^2(k\pi/L).
\]
It follows by squaring the second-kind Chebyshev polynomial, using its roots and $f(\infty)=1$. The paired roots have multiplicity two, with a single unpaired root at $v=1$ for even $L$. Put $F(s)=\prod_k(1-s b_k/x)$. For $s>0$ we have $F(s)=f(x/s)$, so $F(y)=f(\mu)$ and $F'(y)=-\mu f'(\mu)/y$. Since $0\le b_k/x\le1$, $F(s)=\mathbb E(1-s)^N$ for a sum of independent Bernoulli variables with probabilities $b_k/x$. Now $f(x)=F(1)$ and $\Lambda(y)=F(y)+y(1-y)F'(y)$. At $N=0$ the residual is zero, at $N=1$ its magnitude is $(1-y)^2$, and at $N=n\ge2$ it is $(1-y)^n|1-ny|$. The latter is at most $(1-y)^2$ because for $ny>1$, $(ny-1)(1-y)^{n-2}$ is at most one on $[1/n,1]$, with maximum at $2/n$ (an endpoint for $n=2$).

\textbf{Case 2.}
Suppose $x<b_*$ and $z\le\pi/2$. Since $L\sin(\pi/L)\ge2$, $f(x)\le x/L^2\le1/4$. Also $\mu>b_*$, so the product above is nondecreasing as a function of $v$ at $\mu$. Two factors at $b_*$ give $f(\mu)\le(1-y)^2$ and $0\le \Lambda(y)\le f(\mu)$ because $c\ge0$. In detail, $c=f(\mu)-\mu f'(\mu)\le f(\mu)$, and $1-b_*/\mu<1-y$. Both quantities lie between zero and $(1-y)^2$.

\textbf{Case 3.}
For $x<b_*$ and $z\ge\pi$ use $\phi\le\pi/6$, $t\ge3z/\pi\ge3$, $f(x)\le y/t^2$, $f(\mu)\le 1/9$ and $|c|\le1/(3\sqrt3)$. Since $f(x)$ and $y f(\mu)$ both lie in $[0,y/t^2]$, $|f(x)-\Lambda(y)|\le1/18+1/(3\sqrt3)<1/4$.

\textbf{Case 4.}
For $x<b_*$ and $\pi/2<z<\pi$, $c<0$, $t\ge3/2$ and $\Lambda(y)\le y/t^2<1/4$. In the other direction,
\[
 f(x)-\Lambda(y)\le y\cos^2 z/t^2+(1-y)|c|.
\]
After division by $(1-y)^2$ both multipliers increase up to $y=1/2$. It suffices that $\cos^2 z/t^2+|c|\le1/2$. If $t\ge2$, bound this by $\cos^2 z/4+|\sin z\cos z|/\sqrt3\le\cos^2 z/2+\sin^2 z/3$. Otherwise $z<2\pi/3$ gives $|\cos z|<1/2$ and the sum is bounded by $1/9+2/(3\sqrt3)<1/2$. This exhausts the cases and proves the lemma.
\end{proof}

\subsection{The small-mean restriction}
Consider a comb with three internal vertices, all four leaves marked, and $h=12$. This is the parity tree of the five-density draw $(n,\alpha,i)=(18,0.500,48)$ without lookahead. The two nonroot live voltages are $3/8$ and $1/8$, so Theorem~\ref{prop:moment} gives
\[ w=39/41,\qquad \mu=409/328,\qquad V=81/2624 .\]
There is one live odd vertex. The even block $Q$ has rank one and trace $(12/25+1/3)/3$. Hence the conditional support is $\{1,225/164\}$ with mass $81/122$ at the larger point by the mean. Since $f_4(x)=(1-1/x)(1-2/x)^2$,
\[ \frac{\mu^2}{V}\left|\mathbb E f_4(X)-f_4(\mu)\right|=\frac{16195499329}{9317531250}>1.73 . \]
This example excludes a uniform extension to all means. It does not locate the best lower cutoff for $\mu$. At $\mu=1$ the variable is constant and even lengths give $p_L=w$.

\subsection{Variance extrema for unmarked full binary trees}
Let $K$ count internal vertices and $g(j)=2j(2j+1)$. Define
\[
 J(0)=0,\qquad J(k)=g(k)+J(\lfloor(k-1)/2\rfloor)+J(\lceil(k-1)/2\rceil).
\]
Then $V_{\min}=h[J(K)-g(K)]$, attained exactly by recursively splitting the internal counts as evenly as possible, up to exchanging children. Indeed $J(1)-J(0)=6$. For $k\ge1$,
\[
 \Delta J(k+1)=\Delta g(k+1)+\Delta J(\lceil k/2\rceil),
 \qquad \Delta J(j)=J(j)-J(j-1).
\]
The increments are strictly increasing by induction. Thus $J(i)+J(k-1-i)$ is minimized only by the nearest split. Applying the subtree formula of Theorem~\ref{prop:moment} including the root gives $J(k)$ by induction, then subtracting its root gives the stated minimum. The upper extremizer is the comb of Corollary~\ref{cor:comb}. The enumeration included all 100408 unordered full binary shapes with $1\le K\le17$ and confirmed both endpoints and uniqueness. The lower bound here concerns trees without marks.

\subsection{Classical returns and independent arithmetic checks}

For integer $L\ge2$, let $\mathsf U_j$ denote the Chebyshev polynomial of the second kind. The squared polynomial in $\sqrt z$ below is even in its argument and $\mathsf U_{L-1}(1)=L$. Thus
\[
 \frac{1-\mathsf U_{L-1}(\sqrt z)^2/L^2}{1-z}
   =\sum_{j=0}^{L-2}q_j z^j,\qquad
 p_L=1-\eta\sum_{j=0}^{L-2}q_j(P^{2j})_{rr}.
\]
The second identity follows by integrating $1-f_L(1/(1-z))$ in Theorem~\ref{prop:moment}. A closed walk of length $2j$ reaches depth at most $j$, so the live statuses and incident degrees through depth $L-2$ suffice, including degrees at that boundary. This polynomial can suffer severe numerical cancellation in the monomial basis.

We checked the finite sum and the polynomial with rational arithmetic at $L=3,4,8$ for all ordered full binary shapes with one to four internal vertices, all leaf markings and $h=1/2,6$ (1096 cases). A constrained solve for the pseudoinverse of $A=(2I-U-U^\dagger)/4$ also recovers the two moments. A second test covers all ordered rooted trees on one to six vertices with a live root, all subsets of the other leaves marked, and $h=1/3,7/2$ (1030 cases, 900 marked). It includes unary and higher-degree vertices.

In the second test form $m_j=\langle r|A^j|r\rangle$ directly using the reflections in a basis scaled by square roots of incoming conductances. A Hankel recurrence for $m_1,m_2,\ldots$ excludes any atom at zero. For $s$ distinct positive support points the leading $s$ by $s$ Hankel block is positive definite by Vandermonde factorization. The first dependence gives a degree-$s$ polynomial with these roots and nonzero constant term. Extending the recurrence back three places gives $\rho,M_1,M_2$. Both tests agreed exactly with the subtree formulas, which also matched all 5571 nonterminal marked records across the six configurations of Table~\ref{tab:marked}.

\subsection{A separate rational calculation for the 23-vertex pair}
In the unmarked case let $B$ be the even block of $P^2$ before symmetrization. For $j=0,1,2,3$ compute $\eta e_r^{\mathsf T}(I-B)^{-j-1}e_r$ by exact elimination. Diagonal similarity leaves the root entry unchanged. To compute $p_L$ we use
\[ d_k=\eta e_r^{\mathsf T}\mathsf T_k(2B-I)(I-B)^{-1}e_r,\qquad p_L=\frac{L+2\sum_{k=1}^{L-1}(L-k)d_k}{L^2}. \]
Here $d_k=\mathbb E\cos(k\theta)$ since $\cos\theta=2z-1$, avoiding both unitary powering and first-passage generating functions. The resulting rationals agree with direct reflection products at all five dyadic lengths from 4 to 64. Writing $o$ for a leaf, $c=(o,o)$, and $J(X)=(o,X)$, the two unordered shapes are
\[ J^4((J^2(c),(c,c))),\qquad J^3((c,J((c,(c,c))))) .\]

\FloatBarrier
\section{Size information from partial search}\label{app:5}
\subsection{Proof of the partial-search bound}

A frontier entry state must be consistent and closed under the parity and exact-one propagation of Section~\ref{sec:search}. Each child of a lookahead split meets this condition because both values were tested successfully. A child may still be rejected by its own subsequent probing. An initially contradictory root is handled directly.

A closed state with no satisfying extension has dimension at least two. With dimension zero the complete assignment satisfies every clause. With dimension one each undetermined coordinate flips between the two affine points. No clause contains three such coordinates because that would change parity. A fixed true literal forces its partners false. A fixed false literal leaves its partners complementary by parity. Every clause therefore holds on both points, a contradiction.

Each rejected leaf thus enters with at least four affine points. A solved leaf may also enter with several affine points. Its final assignment after forced restarts occupies at least one point of its entry space. The entry spaces of distinct leaves lie within the initial affine space and are disjoint at their first different split. Sound forcing preserves every solution. In a complete subtree of entry dimension $d$, with $\ell$ leaves representing $s$ solutions, this gives
\[
 4(\ell-s)+s\le2^d.
\]
For a negative subtree the size $2\ell-1$ is at most $2^{d-1}-1$. Summing over the frontier and counting the other $N$ vertices proves the bound. This argument depends on probing both values before creating the children. A search that creates immediately inconsistent children needs a different count.

\subsection{Retrospective depth cuts}

We recorded dimensions on entry to nodes of the 149 nonterminal negative trees. For a cut at depth $j>0$, we charge the nodes above that depth and use the entry dimensions at depth $j$ before probing there, whereas the first row charges root probing including restarts, keeps the root in the frontier, and sets $N=0$. The two columns on the right compare the elementary subtree bound $2^{d+1}-1$ and the improved bound, with medians taken over trees still open.

\begin{table}[!htbp]
\small
\centering\small
\caption{Size ceilings on the negative holdout. Both right-hand columns report median $\log_2(U_{\max}/W)$.}
\begin{tabular*}{.93\linewidth}{@{\extracolsep{\fill}}lrrrr@{}}
\toprule
Cut & Open trees & Charged nodes of 6089 & Elementary & Improved\\\midrule
Root after probing&149&149&185.245&183.245\\
1&149&149&184.245&182.245\\
2&145&447&181.956&179.956\\
4&127&1571&178.146&176.146\\
8&58&4775&186.724&184.724\\\bottomrule
\end{tabular*}
\end{table}

No open tree had an improved ceiling within a factor of two. For each individual tree the ceiling decreases weakly, since a split reduces both dimensions by at least one. The population underlying the median changes.

\subsection{A connected obstruction before peeling}

Take the largest component of input $(700,30000)$ with 583 variables, indexed locally from zero. Append fresh $a,b,z,t,w,y$ and $k$ fresh pairs $(p_i,q_i)$ in that order. Append exact-one clauses
\[
 (a,b,z),\ (a,b,t),\ (z,t,w),\ (x_0,z,y),\ (z,p_i,q_i)\quad(1\le i\le k),
\]
where $x_0$ is the first original variable. The graph remains connected. The first two parity rows give $z=t$, whence $w=1$ and closure fixes $z=t=0$. Each pair contributes one free coordinate.

For $k=0$, direct evaluation of the search rule yields a split at variable 149 with score $13^2$ and rejection of both children during probing. Once $z=0$, each additional variable has one open clause, comes after the old variables and scores $3^2$. Every undetermined old variable has at least one open clause by closure. The old candidates keep their priority. New probes neither force nor change old variables and old probes fix no new pairs. Thus the root choice, forced restarts and two rejections persist for arbitrary $k$. The complete tree has $W=3$ despite unbounded residual dimension. Peeling can remove these pairs.

\FloatBarrier
\section{A reversible implementation of the parity update}\label{app:6}
\subsection{Clean unit insertion}

Use $k$ active variables and $m$ hardwired positive triples. The input is a consistent reduced row echelon matrix $R$ over $\mathbb F_2$ with $k$ pivot-indexed rows of width $k+1$ including the right-hand side, with missing rows set to zero. A one-hot vector $x$ selects a variable and $v$ is its proposed value, using $(0,0)$ as a dummy pair. Neither the target matrix $Y$ nor the flag $f$ need start at zero; the circuit acts as
\[
 (R,x,v,Y,f,0)\mapsto(R,x,v,Y\oplus R',f\oplus b,0).
\]
Here $b$ flags inconsistency and $R'=R$ on failure. With fixed wiring and no QRAM, compute
\[
 r=(x^{\mathsf T},v)\oplus x^{\mathsf T}R,\qquad
 u_0=0,\quad u_j=u_{j-1}\lor r_j,\quad p_j=u_j\oplus u_{j-1}\quad(1\le j\le k).
\]
The reduced row vanishes at old pivots. $p$ selects the first remaining variable or is zero. Set
\[
 d_i=p_i\oplus\bigoplus_{j=1}^k p_jR_{ij},\qquad
 R'_{ij}=R_{ij}\oplus d_i r_j\quad(1\le j\le k+1),\qquad b=r_{k+1}(1-u_k).
\]
A new pivot occupies an empty row. The update writes that row and clears the pivot from the others while preserving the previous pivots. Without a new pivot, $b$ distinguishes contradiction from redundancy. After writing the target, reverse the computation of $d,p,u,r$.

The forward scratch computation uses $k(k+1)+k+k^2$ Toffolis, including an explicit prefix OR with a zero input, and writing the target uses $k(k+1)+1$. The full sequence has $5k(k+1)+1$ Toffolis, $k(k+1)+12k+2$ CNOTs, and two X gates, with $4k+2$ scratch bits (including $u_0$) and serial depth bounded by total gate count. Exhaustive gate-level tests over all consistent canonical matrices for $1\le k\le4$, every coordinate, both values, and the dummy input give 3184 checks of the target, conflict bit, input preservation, and cleanup against solution-set enumeration.

\subsection{A functional specification for a full node}

The node input contains a closed matrix and an active flag. The outputs are a reject, solved or split tag, a branch index and the normalized matrix following forced restarts. For a split, append the choice bit and propagate it to form a child. Retain the parent for uncomputation. For a fixed formula the initial matrix can be computed classically.

A pivot row with no other variable entry fixes its coordinate to the right-hand side. Scan all clauses. Reject two fixed ones in any triple. When a fixed one has an undetermined partner, request a zero for that partner. Select the first request by prefix OR and insert it. Each new insertion increases rank. A final scan detects any remaining conflict. Idle scans use the dummy and status flags. Including the initiating assignment, $k+2$ slots suffice. Every demand remains valid under consistent refinements. Induction on inserted demands shows that any closed result satisfies every demand from another order, establishing order independence including contradictions.

Rank candidates by decreasing number of open incident clauses and then increasing local index. Compute all trial results, then use only the first candidate with any failed value. Reject on two failures for that candidate. On a single failure, keep the surviving state and restart. If no trial fails, retain the first maximum of the product score in candidate order. A solved node has no candidates. Each restart fixes a coordinate, allowing at most $k+1$ rounds with idle rounds masked.

\subsection{Gate bounds and comparison checks}

Let $b=\min(k,50)$, $s=\lceil\log_2(k+m+2)\rceil$. With bounded fan-in Boolean operations one can compute incident counts by ripple counters, find the top $b$ by repeated maximum scans with masking and form products by schoolbook multiplication. The full trial cost includes the unit update and the scan in the first two rows of Table~\ref{tab:gates}. In the forward Boolean computation each intermediate bit is retained. An AND writes its bit with a Toffoli, while XOR, negation and copying use Clifford gates.

\begin{table}[!htbp]
\small
\centering\small
\caption{A conservative circuit construction. Boolean gate counts refer to forward computation. A round may be followed by a restart.}\label{tab:gates}
\begin{tabular*}{.99\linewidth}{@{\extracolsep{\fill}}p{.32\linewidth}p{.30\linewidth}p{.30\linewidth}@{}}
\toprule
Operation & Per invocation & Invocations per round\\\midrule
Unit insertion and flag & $3k(k+1)+1$ ANDs & one per update slot\\
Find fixed variables, check clauses, select demand & $O(k^2+m)$ gates & at most $2b(k+2)$ scans\\
Open counts and stable candidate selection & $O((m+bk)s)$ gates & once\\
Propagate trials & $O((k+2)(k^2+m))$ gates & at most $2b$ trials\\
Count, multiply, compare and select state & $O(b(ks+s^2+k^2))$ gates & once\\\bottomrule
\end{tabular*}
\end{table}

The resulting count for a node is
\[
 H=O\!\left((k+1)\left[b(k+2)(k^2+m)+(m+bk)s+b(ks+s^2+k^2)\right]\right).
\]
Store, copy and uncompute as in Bennett's reversible simulation. This gives at most twice the forward AND count in Toffolis and $O(H)$ workspace and serial depth. A path reconstructed from the root uses at most $k+1$ node evaluations up to constant factors. For $m=O(k)$ the node bound is $O(bk^4)$. It excludes superposition access to arbitrary input formulas, synthesis of the walk reflections, routing, higher controls and error correction. The construction supplies an upper bound and allows considerable scope for optimizing space and recomputation.

An independent classical reference implementation evaluates every candidate before selecting the first failed trial; we compared its pre- and post-normalization assignments, split index, and terminal status against the original solver at every node across the 1200 small inputs on the largest unpeeled component (Table~\ref{tab:oracle}). Changing the candidate width tests list truncation, and the width-50 run reproduces all archived sizes and marked-leaf counts. For example, at $(12,10003)$ four candidates share a maximum score of 39; the selected local index is 10 with three open clauses (whereas index 0 has two), so a tie break by minimum index alone would alter the split.

\begin{table}[!htbp]
\small
\centering\small
\caption{Functional comparison of the node specification. No mismatches occurred.}\label{tab:oracle}
\begin{tabular*}{.9\linewidth}{@{\extracolsep{\fill}}rrrrrr@{}}
\toprule Width & Nodes & Restarts & Splits & Rejections & Solved leaves\\\midrule
50 &35944&1792&17372&174&18398\\
3 &35956&1075&17378&180&18398\\\bottomrule
\end{tabular*}
\end{table}

These full-node checks verify the Boolean specification, while only the single-unit subroutine above is compiled to explicit gates.

\FloatBarrier
\section{Numerical validation and exact examples}\label{app:7}
\subsection{N1 and N2. Reflection matrices and the conditional law}
We formed both reflection matrices explicitly and used the real Schur form of their orthogonal product. A rotation block represents two conjugate phases, with combined weight given by the squared root coordinates of the two Schur columns. We folded to $|\theta|\in[0,\pi]$, which retains all information for this real root measure. Repeated phases were compared by total mass. Near-zero rotations below $10^{-10}$ radians were combined with the invariant space. We checked its dimension against the number of marks and checked for ambiguous phases up to $10^{-8}$.

The 60396 small cases cover all ordered full binary trees on 3 through 13 vertices, all leaf markings and $h=1/2,6,64$. Another 1128 runs cover balanced, random, comb and nonbinary trees with different marking patterns, including 8 selected runs at 511 or 1023 vertices. The run counts include repeated geometries. For each case we deleted marked leaves, independently constructed weighted reflectors by row operations, and compared the original conditional root law with the weighted root law on their folded phase axis. Because $Q<I$, the two live column spaces have trivial intersection and $\ker(G)$ is their common orthogonal complement of dimension $M$; we checked this dimension on the original and weighted walks separately. Wasserstein distance integrates the absolute difference of the two cumulative laws, and the cumulative comparison joins adjacent phase values within $10^{-9}$ radians.

\begin{table}[!htbp]
\small
\centering
\caption{Spectral validation. Entries are upper roundings of the largest observed discrepancies. Lengths for the last row are 2, 3, 4, 5 and the powers of two from 8 through 1024.}
\begin{tabular*}{.95\linewidth}{@{\extracolsep{\fill}}lr@{}}
\toprule
Quantity across 61524 runs & Maximum discrepancy\\\midrule
Entry of $U^{\mathsf T}U-I$ & $5.56\times10^{-16}$\\
Zero-phase mass (absolute) & $2.35\times10^{-14}$\\
Conditional mean (relative) & $1.02\times10^{-12}$\\
Variance (absolute divided by $\max(1,V)$) & $4.83\times10^{-12}$\\
Wasserstein distance on folded phases (radians) & $6.56\times10^{-14}$\\
Cumulative mass at matched cluster boundaries & $8.07\times10^{-14}$\\
$|p_L-w-(1-w)p_L^{\rm weighted}|$, twelve lengths & $7.54\times10^{-13}$\\\bottomrule
\end{tabular*}
\end{table}
The largest relative discrepancy in the fourth moment of $X$ was $6.42\times10^{-8}$ on a comb at $h=256$. A first-passage expansion of each walk in exact rational arithmetic gave identical values through order four. High inverse moments amplify very small spurious spectral weights.

\begin{figure}[!htbp]
\centering
\includegraphics[width=.86\linewidth]{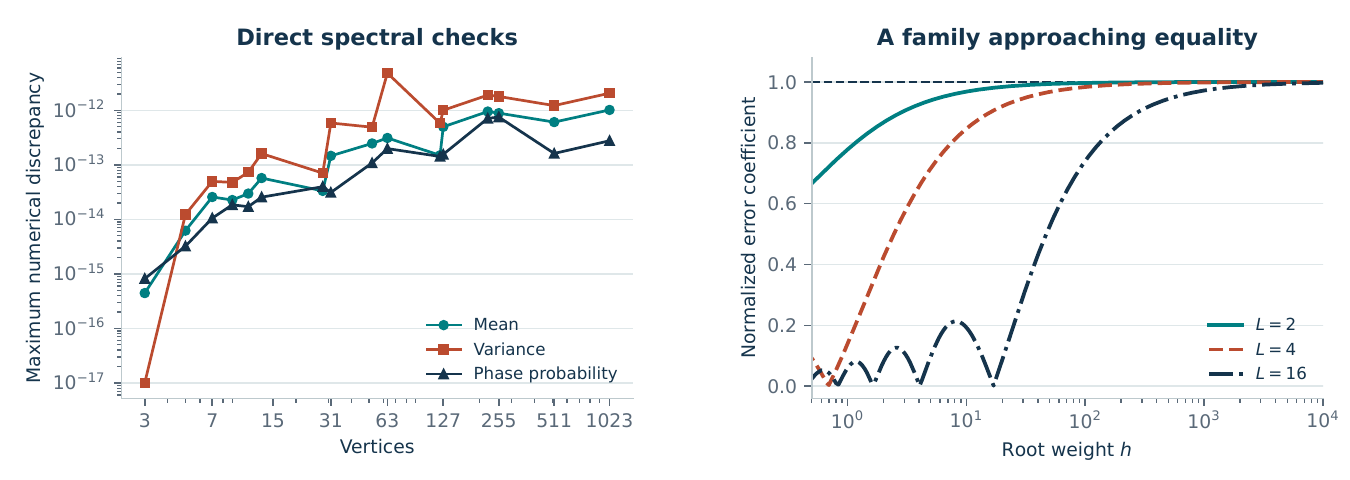}
\caption{Left, maxima by size for three rows of the preceding table, with a plotting floor of $10^{-17}$. Right, $\mu^2|\mathbb E f_L(X)-f_L(\mu)|/V$ for the perfect seven-vertex tree in Theorem~\ref{thm:uniform}. For $L=2$ this ratio is $(6h+1)/(6h+3)$. For each fixed even length the limit is one.}
\end{figure}

\subsection{N4 and N6. Quantum registers and reversible updates}
The register tests use dense controlled powers, Hadamards, inverse Fourier rotations, swaps and identity padding. With two to eight phase bits, 1596 simulations gave maximum zero-outcome discrepancy $3.79\times10^{-14}$ against amplitude accumulation. The full distributions agreed with Fourier transforms of the walk histories to $3.90\times10^{-14}$. Padding leakage was zero.

Forty sparse superpositions at one to four variables tested complex amplitudes, cleanup, and reversal of the unit update of Appendix~\ref{app:6}, achieving fidelity above $1-4\times10^{-15}$ (the gates act as basis permutations; both N4 and N6 test ideal unitaries rather than fault-tolerant compilation).

\subsection{N3. Matching moments, sharpness and endpoint tests}

\textbf{Difference at the first separating length.} In Theorem~\ref{thm:finite}, the initial difference $H_A-H_B$ has constant coefficient $2/3$. At one replacement, if the first unequal coefficient is $d$ at order $j$, the next difference starts with $(2/3^5)d^2$ at order $2j+3$. The five denominators at zero are all 3. Each of the next $b$ unit ancestors multiplies the coefficient by $1/9$. The last root multiplies it by $h/(1+2h)^2$, whether or not its left leaf is marked. The leading Chebyshev coefficient gives the signed gap
\[
 p_{4b}^{A}-p_{4b}^{B}=
 -\frac{4^{4b-1}}{(4b)^2}\frac{h}{(1+2h)^2}\,9^{-b}
 \left(\frac{2}{3^5}\right)^{b-1}\left(\frac23\right)^b .
\]
In particular the exponential base after collecting powers of $b$ is $1024/6561<1$. The decay is uniform in the choice of $h$ since $h/(1+2h)^2\le1/8$. For $h=D+1$ the closed form agrees exactly with direct rational expansions for both marking choices in each row of Table~\ref{tab:ladder}. The last gap is smaller than double-precision unit roundoff at one.

\begin{table}[!htbp]
\small
\centering
\caption{Moment matching for two trees at each size, unmarked or with a common marked left leaf at the last root. The absolute gap is the same for both choices.}\label{tab:ladder}
\begin{tabular*}{.94\linewidth}{@{\extracolsep{\fill}}rrrrrrr@{}}
\toprule
$b$&$W$&$D$&$h$&Matched order&First length&Absolute gap\\\midrule
2&17&6&7&1&8&$3.59676\times10^{-4}$\\
4&57&10&11&3&16&$1.46397\times10^{-6}$\\
8&209&16&17&7&32&$1.44933\times10^{-10}$\\
16&801&26&27&15&64&$8.20490\times10^{-18}$\\\bottomrule
\end{tabular*}
\end{table}

\textbf{Fixed-risk checks.} Table~\ref{tab:crossings} tests Corollary~\ref{cor:risk} at the 5\% false-positive target. We selected the common weight in each row to place the threshold between the responses. The decimal weights are exact rationals. In contrast to Table~\ref{tab:ladder}, these weights are smaller than $D$. The examples address rejection of unmarked trees only.

\begin{table}[!htbp]
\centering\small
\caption{A one-bit difference at the same risk. The first $b-1$ moments agree. At $L=4b$ the probabilities straddle $p_*\approx0.273779335014475$. The last two columns are the minimum passing lengths for A and B. Probabilities are rounded for display.}
\label{tab:crossings}
\begin{tabular*}{.99\linewidth}{@{\extracolsep{\fill}}rrrrrr@{\quad}rr@{}}
\toprule
$b$ & $W$ & $h$ & $L$ & $p_L^A$ & $p_L^B$ & A & B\\
\midrule
2 & 17 & 1.52 & 8 & 0.273179185016 & 0.274255841122 & 8 & 16\\
4 & 57 & 2.37415 & 16 & 0.273777044604 & 0.273782103146 & 16 & 32\\
8 & 209 & 4.0365276805 & 32 & 0.273779334756 & 0.273779335268 & 32 & 64\\
\bottomrule
\end{tabular*}
\end{table}

For each pair we expanded the passage functions exactly at zero and one and recovered the probabilities from~(\ref{eq:zero}). Independently, we applied the local reflections to rational coordinates in a basis with each nonroot vector scaled by $\sqrt h$, weighting squared nonroot coordinates by $h$ in the norm. Both methods agreed at every dyadic length from 4 through $2L$. At $L/2$ the common probability exceeds $p_+$, and $p_L^A,p_{2L}^B<p_-<p_+<p_L^B$ with the rational bracket in Appendix~\ref{app:1}; in the final row the probability gap is only $5.12\times10^{-10}$.

\textbf{Additional equalities and threshold tests.} The two 23-vertex trees were found in a search over unordered full binary shapes, selected root weights, and lengths (enumeration of variance extrema covers all $1\le K\le17$, while threshold-crossing search covers a subset of shapes and parameters).

At 17 vertices, depth 6 and $h=10$ we found two trees with $\mu=161$, $V=3760$ but $p_4=0.86887665$ and $0.89959088$. Enumeration shows that for smaller unmarked full binary trees, fixing size, depth and variance at common $h$ already specifies the unordered shape. Adding a new root with a marked left leaf and either tree on the right gives two 19-vertex trees with $R=1$, $w=10/11$, $\mu=181/11$ and $V=6480/11$. Their $p_4$ values are 0.93414438 and 0.94086312. Both satisfy the positive-case floor.

For a smaller crossing with unequal variances, put $o$ for a leaf, $c=(o,o)$ and $d=(c,o)$. The pair $((d,c),c)$ and $(((c,c),o),c)$ has $W=13$, $D=4$ and, at $h=6$, variances 660 and 792. The risks at length 16 round to 0.0493795 and 0.0511664. Sampling 100000 binomial decisions for each gave 0.04902 and 0.05106. Only the exact comparisons determine which side of the target each risk occupies.

\textbf{Uniform bound.} Among 2535 configurations across 133 lengths (1 through 128 and powers of two from 256 to 4096), 1446 had $\mu\ge4$ and $V>0$. The largest normalized error was 0.99967464 on the seven-vertex tree at $h=1024$, $L=2$. In N1--N2 and N5, respectively, 15486 and 2469 eligible records gave maxima 0.994833 and 0.968787 rounded upward. A separate floating-point test of the tangent inequality evaluated five million triples, sampling $\mu$ from 4 to $10^6$, $x$ from 1 to $10^7$, and lengths from 1 to 4096, including explicit endpoint checks.

\textbf{Upper limits.} We also recomputed the endpoint test of Corollary~\ref{cor:limit} at 16 weights including $3/2$, $1\le J\le10$, all nine grid lengths and $q\in\{1/4,p_*,0.4,0.6,0.9\}$. Of 7200 tests, 3654 passed. Direct spectra for every implied unordered shape with $1\le K\le J$ gave 167439 comparisons counting repetitions. None exceeded the target by more than $10^{-12}$. This floating-point grid is separate from the exact arithmetic in Appendix~\ref{app:1}.

\subsection{N5. Five densities without satisfiability filtering}
For each of six sizes $n=18,24,30,36,42,48$ and five densities we made 100 independent draws without satisfiability screening. We used stochastic rounding of the clause count and independent ordered triples of distinct indices. We retained the component with the most clauses, using original order for ties. CaDiCaL checked component labels. Among 3000 distinct input hashes, 2322 components were positive and 678 negative. The four configurations share each input. Peeling precedes parity lookahead and retains the original $h$. No tree exceeded the cap of 32767 vertices. The largest had 5675 vertices.

Write $\alpha=d_{\rm int}/1000$, where $d_{\rm int}$ takes values 500, 560, 626, 680 and 750. For each index $i=0,\ldots,99$, initialize Python's random generator with
\[ 2026121705000000+10^7 n +1000d_{\rm int}+i. \]
The first draw determines stochastic rounding. Each subsequent call to \texttt{sample(range(n),3)} produces one ordered triple. We use separate seeds and the same search implementation as for the first small sample.

For every nonterminal tree we computed the ideal probability at each of the nine lengths from 4 to 1024. A separate first-passage calculation with rational coefficients recovered $w$, $\mu$, and $V$ from derivatives at one, agreeing on all 9436 nonterminal records to within $9.25\times10^{-16}$ (relative to $\max(1,|\text{exact}|)$).

\begin{table}[!htbp]
\small
\centering
\caption{Positive components in N5. Better and worse compare per-tree mean absolute errors over nine lengths with tolerance $10^{-10}$. Rows omit different terminal roots. Lookahead uses parity in both rows.}
\begin{tabular*}{.98\linewidth}{@{\extracolsep{\fill}}lrrrrrr@{}}
\toprule
Method& Trees & MAE of $w$ & MAE of $\widehat p_L$ & Better & Worse & $\mu\ge4$\\\midrule
Direct &2322&0.003074&0.000617&2295&27&1206\\
Parity &2199&0.001110&0.000249&2016&63&465\\
Parity lookahead &2119&0.000236&0.000156&1738&147&0\\
Peeled lookahead &1959&0.000158&0.000102&1397&239&0\\\bottomrule
\end{tabular*}
\end{table}

\begin{figure}[!htbp]
\centering
\includegraphics[width=.98\linewidth]{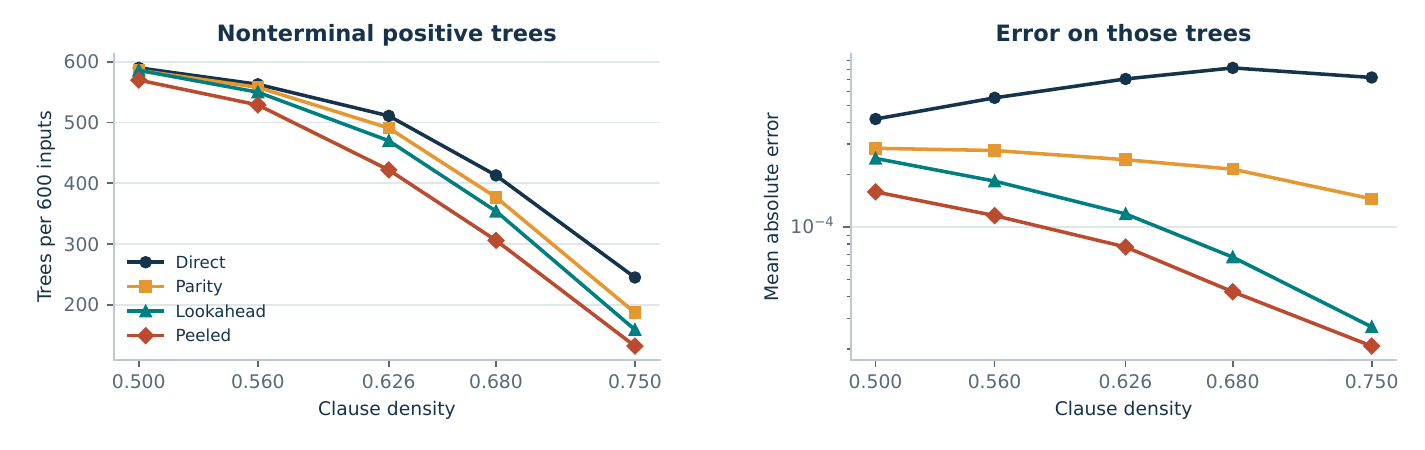}
\caption{N5 by density. The left panel counts positive components requiring a walk. The right panel uses those same components in each method and averages absolute prediction error over nine lengths and then over components. The vertical scale is logarithmic on the right.}
\end{figure}

\textbf{Negative components.} The direct rule predicted 675 of 678 minima. All three misses have $n=36$, densities $0.626,0.68,0.75$ and zero-based indices 76,12,48 respectively. Each is an 11-vertex comb with $h=30$. At $L=32$ the approximation is 0.27232023 while the exact response is 0.27831583, giving a false-positive risk of 0.05927. The required length is 64. Parity without lookahead predicted all 159 nonterminal minima. Both lookahead configurations rejected every negative component at its root. This fresh sample therefore cannot validate nonterminal rejection for lookahead.

\textbf{Paired changes.} On 1959 paired nonterminal positive cases, the conditional variance decreased on 1254, tied on 704, and increased once: at $(n,\alpha,i)=(24,0.56,98)$, size fell from 19 to 11 yet $V$ rose from $113724/1027775$ to $120528/969815$. Mean absolute error fell on 1095 pairs, tied within $10^{-10}$ on 704, and increased on 160. The small-mean parity counterexample in Appendix~\ref{app:4} also comes from this panel. All comparisons in N5 concern the selected largest component, which can be satisfiable even when another component is unsatisfiable.

\subsection{Sampling seeds and bootstrap protocols}\label{sec:seeds}
Table~\ref{tab:seeds} consolidates all deterministic instance seeds, index ranges, and bootstrap RNG streams used across Sections~\ref{sec:search}--\ref{sec:results} and Appendices~\ref{app:3} and~\ref{app:8}.

\begin{table}[!htbp]
\small
\centering
\caption{Deterministic sampling seeds, index ranges, and bootstrap RNG parameters.}\label{tab:seeds}
\begin{tabular}{@{}lp{.64\linewidth}@{}}
\toprule
Experiment & Seed / index specification\\
\midrule
Main formula generator & Seed $202610252301+1000003n+\mathrm{index}$ (clause count by stochastic rounding of $0.626n$)\\
Small detector panel (Sec.~\ref{sec:tests}) & First draw at indices 10000--10199 for $n=12,18,24,30,42,60$ (1200 inputs)\\
Exploratory negative set (Sec.~\ref{sec:tests}) & First 100 UNSAT largest components starting at index 20000 for $n=120,240,400,600,1000$\\
Held-out negative set (Sec.~\ref{sec:tests}) & First 50 UNSAT largest components from index 30000 at $n=700,900,1100$\\
Five-density N5 panel & Seed $2026121705000000+10^7 n+1000d_{\rm int}+i$ ($i=0,\ldots,99$; $d_{\rm int}\in\{500,560,626,680,750\}$)\\
Paired peeling study (Sec.~\ref{sec:peel}) & Indices 0--199 at $n=600,1000,1200,1600$; 10000 paired bootstrap draws (seed 261216; hard-50 seed 7001)\\
Scaling archive (Sec.~\ref{sec:results}) & Indices $0$ to $N_n-1$ at $n=1600$ (1000), $2000$ (200), $2400$ (1000), $2800$ (200), $3200$ (200)\\
Scaling bootstrap (Table~\ref{tab:gaps}) & 20000 paired draws (NumPy seed 20261216), sampling index-sorted arrays at $n=1600,2400,3200$ in order\\
Five-size fits (Appendix~\ref{app:fits}) & 10000 paired draws (NumPy seed 20261223) shared across fits and the band in Figure~\ref{fig:fits}\\
Simultaneous / subset checks & 10000 paired draws: ablation \& simultaneous band (seed 4538), shared high-conflict quarter (seed 125)\\
\bottomrule
\end{tabular}
\end{table}

\FloatBarrier
\section{Additional controls for the witness comparisons}\label{app:8}
\enlargethispage{2\baselineskip}
\begingroup
\setlength{\intextsep}{6pt plus 2pt minus 2pt}
\setlength{\textfloatsep}{6pt plus 2pt minus 2pt}
\renewcommand{\arraystretch}{1.05}
\subsection{Paired changes under peeling}
At $n=1600$, peeling removes a median of 69 clauses and lowers the median number of active variables from 1362 to 1220, while all 800 formulas retain one nonempty component (see Figure~\ref{fig:peeling} in the main text). Rerunning only the largest original component gives median D/B node ratios of 0.579, 0.641, 0.655, and 0.787, confirming that the effect persists when small disconnected components are excluded. In the largest size group the median within-instance interaction $(F_D/F_B)/(F_C/F_A)$ is $1.000\ [0.988,1.001]$, giving little evidence that parity amplifies the typical proportional benefit of peeling. The 90th percentiles of $F_B$ and $F_D$ are 1279 and 961, with ratio $0.751\ [0.624,0.966]$. Selecting the 50 largest CryptoMiniSat conflict counts on these 200 inputs yields a smaller reduction, median D/B of $0.867\ [0.800,0.920]$ with reselection (Table~\ref{tab:seeds}), with 42 of 50 inputs benefiting.

At $n=1600$, median D/B ratios for trial assignments (counting both probes per candidate), maximum visited depth, and 64-bit row XOR operations (including initialization and undo) are 0.814, 0.532, and 0.832, while the depth-adjusted proxy ratio is $0.621\ [0.596,0.642]$ using the new parity nullities. Excluding preprocessing, the concurrent C++ search-time ratio D/B at $n=1600$ is 0.857, yet D remains a median 17.9 times slower than C (timing runs end at $n=1600$).

\subsection{Sample sizes and implementation checks}
The main sample comprises 2600 instances (Table~\ref{tab:levels}). The C++ search agrees with the Python reference counts and cap indicators on 320 checks across four search modes at $n=600$, 800, 1000 and 1200. Of 200 main searches at $n=3200$, 43 exceeded the initial four-hour limit. All were rerun to completion. The longest recorded run took 77.4 h and visited 11929034 vertices. All $F$ values used for the main comparisons are uncensored.

\begin{table}[!htbp]
\small
\centering
\caption{Main sample. Quantiles use the empirical inverse distribution function. The last column is the median of the within-instance ratio.}
\label{tab:levels}
\begin{tabular*}{.96\linewidth}{@{\extracolsep{\fill}}rrrrrrr@{}}
\toprule
$n$ & Instances & Median $n_{\rm eff}$ & Median $d$ & Median $F$ & 90th percentile of $F$ & Median $\Qd/F$\\
\midrule
1600&1000&1362&360&240&1042&434.7\\
2000&200&\multicolumn{1}{r}{1700}&448&878&5878&318.9\\
2400&1000&2041&539&4681&37658&181.5\\
2800&200&\multicolumn{1}{r}{2380}&627&21144&320346&105.3\\
3200&200&2718&715&121942&1521045&54.1\\
\bottomrule
\end{tabular*}
\end{table}

\subsection{Sensitivity to the quantile and the set of hard inputs}
Figure~\ref{fig:gaps} in the main text displays the quantile-resolved slope gaps across percentiles. Pairing inputs across solvers preserves their dependence in a bootstrap sample, but the instances at a given rank can differ. At $n=3200$ only nine of the twenty largest $F$ values occur among the twenty largest ternary Kissat conflict counts. Across all five classical configurations, the overlap ranges from nine to eleven with timeouts ranked above finite counts. Thus the marginal 90th percentiles concern partly different formulas.

As a sensitivity check, place all five unknown CryptoMiniSat costs $C$ at their lower bound of one or above all observed costs. The 180th order statistic at $n=3200$ then lies between 1652755 and 2154202. The smallest possible later slope of this configuration is $1.25\ln(1652755/94703)\approx3.574$, above the ternary Kissat slope of $3.250$. Thus the later 90th-percentile point gaps in Table~\ref{tab:gaps} are unchanged for any ordering of the missing values. The overlap of the CryptoMiniSat and $F$ top twenties, however, changes from eight to eleven between the two extremes. This check concerns the point estimates, without imputing the missing counts as observations.

We also compare conditional medians on the quarter with the most CryptoMiniSat conflicts at each size (including timeouts, reselecting the quarter in 10000 paired resamples; Table~\ref{tab:seeds}). Fixing the configuration among the other four with the lowest observed conditional median slope per window gives $\Qz$ gaps of $0.132\ [-0.075,0.343]$ and $0.401\ [-0.290,1.346]$, both straddling zero.

Finally, we constructed an approximate simultaneous band for the $\Qz$ gaps across two windows, 13 quantiles ($0.10,0.20,0.25,0.30,0.40,0.50,0.60,0.70,0.75,0.80,0.85,0.90,0.95$), and the four non-timeout configurations using the 95th percentile of the maximum standardized centered bootstrap error (10000 paired draws; Table~\ref{tab:seeds}). At the 90th percentile the smallest lower endpoints are $-0.283$ and $-0.072$, confirming sensitivity to quantile selection across this shared scaling archive.
\endgroup

\end{document}